\documentclass[aps,prd,reprint,floatfix,superscriptaddress,nofootinbib]{revtex4-2}
\usepackage[T1]{fontenc}
\usepackage{lmodern}
\usepackage{amsmath,amssymb,bm}
\usepackage{graphicx}
\usepackage{needspace}
\usepackage{xcolor}
\newcommand{\aav}{\alpha_{\mathrm{av}}}
\newcommand{\Ba}{\mathcal B}
\newcommand{\Ma}{\mathcal S}
\newcommand{\Cc}{\mathcal C}
\newcommand{\Cb}{\overline{\mathcal C}}
\newcommand{\sigmag}{{\sigma_{\rm G}}}
\newcommand{\xicos}{{\xi}}
\usepackage[colorlinks=true,linkcolor=blue,citecolor=blue,urlcolor=blue]{hyperref}
\usepackage{orcidlink}
\usepackage[normalem]{ulem}

\newcommand{\Hc}{\mathcal H}
\newcommand{\Rc}{\mathcal R}
\newcommand{\dd}{\mathrm d}
\newcommand{\be}{\begin{equation}}
\newcommand{\ee}{\end{equation}}
\newcommand{\rr}{\tilde r}
\newcommand{\Kr}{K(\tilde r)}
\def\lsim{\mathrel{\rlap{\lower4pt\hbox{\hskip0.5pt$\sim$}}
 \raise1pt\hbox{$<$}}}         
\def\gsim{\mathrel{\rlap{\lower4pt\hbox{\hskip0.5pt$\sim$}}
 \raise1pt\hbox{$>$}}}

\begin{document}

\title{The Threshold for Primordial Black Hole Formation:\\  Acoustic Response and Shape Parameters}

\author{Ilia Musco\,\orcidlink{0000-0003-1931-0642}}
\email{ilia.musco@ung.si}
\affiliation{Center for Astrophysics and Cosmology, University of Nova Gorica, Vipavska 13, POB 301, 5000 Nova Gorica, Slovenia}
\author{Antonio Riotto\,\orcidlink{0000-0001-6948-0856}}
\email{antonio.riotto@unige.ch}
\affiliation{D\'epartement de Physique Th\'eorique and Gravitational Wave Science Center (GWSC), Universit\'e de Gen\`eve, 24 quai E.~Ansermet, CH-1211 Geneva, Switzerland}

\date{\today}

\begin{abstract}
\noindent In a radiation dominated universe the linear gravitational potential is the uniform volume average of its primordial value within a sphere whose radius is the sound horizon.   This simple real-space picture retains the full wavelength dependence and allows  us to follow the linear acoustic response of the overdensities that give rise to primordial black holes, relating this response to the geometry of their initial compaction profiles. Using numerical threshold sequences, we show that, although the critical peak compaction depends mainly on the peak-curvature parameter $\alpha$, the critical interior mean can depart substantially from the commonly adopted value $\simeq0.4$, the so-called ``universal threshold'' in the literature. We characterize these geometrical differences through two further shape parameters, the interior contrast $\eta$ and the curvature $\aav$ at the maximum of the averaged compaction, studying their role in the linear acoustic response. We then provide a simple one-parameter threshold fit, improving the accuracy of previous analytic estimates and updating the prescription for representative profiles built from the cosmological power spectrum by incorporating the additional shape parameters. A three-parameter calibration reproduces the thresholds of the families studied to within about one per cent. Together, these results relate the dominant and residual profile dependence of the primordial black hole threshold to the geometry and linear acoustic response of the initial perturbation.
\end{abstract}

\newskip\savedAuthorEmailFootins
\savedAuthorEmailFootins=\skip\footins
\skip\footins=25pt plus 2pt minus 2pt
\AddToHookNext{shipout/after}{\global\skip\footins=\savedAuthorEmailFootins}
\maketitle

\section{Introduction}\label{sec:intro}
\noindent
Primordial black holes may form in the radiation dominated era when large curvature perturbations re-enter the Hubble horizon~\cite{Carr:1975qj} (for recent reviews, see~\mbox{\cite{Carr:2026hot,Riotto:2024ayo}}). The formation process is usually studied in spherical symmetry, while the initial conditions are set on super-horizon scales through the gradient expansion~\mbox{\cite{Salopek:1990jq,Polnarev:2006aa,Harada:2015yda}}, where pressure gradients are small and cosmological adiabatic perturbations are fully specified by a time-independent curvature profile~\cite{Lyth:2004gb}. Numerical simulations then follow their non-linear evolution~\cite{Niemeyer:1999,Shibata:1999zs,Musco:2004ak,Musco:2008hv,Musco:2012au}.
The perturbation amplitude is conventionally evaluated at horizon crossing~\cite{Niemeyer:1999,Musco:2004ak};
here we use the enclosed density contrast extrapolated from the super-horizon growing mode~\cite{Polnarev:2006aa}.


The dependence of primordial black hole formation on the initial profile was investigated in~\cite{Nakama:2013ica},
which proposed a criterion based on two parameters describing the central region and the transition to the background.
The relevance of profile shape to cosmological abundance calculations was highlighted in~\cite{Germani:2018jgr},
combining peak theory and numerical results to show the sensitivity of the abundance to the shape of the inflationary power spectrum.
Subsequent numerical and analytic studies characterized the profile dependence of the threshold through the geometry of the compaction peak~\cite{Musco:2018rwt,Escriva:2019phb}.
The numerical analysis compared centered and decentered profiles with different compensation scales, clarifying the relation between local and averaged amplitudes and motivating the compaction maximum as a common reference scale~\cite{Musco:2018rwt}.
An analytic description based on an approximately universal critical interior mean $\Cb_c\simeq0.4$ was developed in~\cite{Escriva:2019phb}.
Both descriptions relate the threshold primarily to the normalized curvature of the compaction peak.
The analytic description was extended to other equations of state~\cite{Escriva:2020wxv}
and provided a key ingredient of the power-spectrum prescription of~\cite{Musco:2020jjb}.
Related studies address the effects of the non-linear curvature--density relation on primordial black hole formation and abundance~\cite{Young:2019nonlinear}
and the impact of primordial non-Gaussianity on the threshold~\cite{Kehagias:2019eil}
and abundance~\cite{Ferrante:2023ng}.
Primordial black hole formation has also been studied during the QCD epoch~\cite{Franciolini:2022qcd,Escriva:2022qcd,Musco:2024qcd}
and the electroweak transition~\cite{Blas:2026moon}.

The competition between sound propagation and gravitational collapse already provides a physical basis for analytic estimates of the PBH threshold~\cite{Harada:2013epa}.
Here we investigate how the initial profile geometry enters the linear acoustic response, providing a geometrical and acoustic interpretation of the profile dependence of the primordial black hole threshold. Our key observation is simple: in a radiation fluid, the linear gravitational potential in real space is the volume average of its primordial value within a sphere of radius equal to the sound horizon~\cite{Bashinsky:2002pc}. As the sound horizon grows, this average samples the initial profile shell by shell, making the acoustic response sensitive to how the perturbation is distributed in space, not only to its amplitude. This description retains the full wavelength dependence of the density and fluid velocity and, through the linearized Einstein and fluid equations, connects the initial profile geometry to its acoustic response.

We first relate the compaction function to the linear acoustic response, using a Gaussian profile as an example. We then supplement $\alpha$ with two further shape parameters: the interior contrast $\eta$, and the curvature $\aav$ at the maximum of the averaged compaction, which samples the profile beyond the ordinary peak. The initial non-linear profiles are specified at leading order in the super-horizon gradient expansion~\cite{Polnarev:2006aa,Harada:2015yda,Young:2019nonlinear}; their weak-amplitude limit provides the acoustic reference. The geometrical parameters and growing-mode relations are kept general for a constant equation of state $p=w\rho$, while the acoustic application and threshold calibration are specialized to radiation.

Here we compare several families of Type-I initial curvature profiles, for which the areal radius increases monotonically with the comoving radial coordinate. The corresponding perturbations have a single dominant compaction peak and include centered and decentered density profiles with different compensation scales. We ask how far the actual critical interior mean departs from the reference value $\simeq0.4$ discussed in~\cite{Escriva:2019phb,Kehagias:2024kgk}. At fixed $\alpha$, the peak threshold depends only weakly on the profile, while its interior mean can vary considerably. Combining $\alpha$, $\eta$ and $\aav$ characterizes the profile more completely and reduces the residual threshold differences to about one per cent for the curvature profile families studied. Finally, we update the prescription of~\cite{Musco:2020jjb} using a new one-parameter fit and compute the three parameters for representative profiles built from the primordial power spectrum.

The paper is organized as follows. Section~\ref{sec:start} derives the real-space Green's function of the radiation-era potential. Section~\ref{sec:average} expresses the potential, comoving curvature and comoving density contrast through spherical averages. In Sec.~\ref{sec:linearresponse} we reconstruct the fluid-velocity response, illustrate it with a Gaussian profile, and express it through compaction averages. Section~\ref{sec:geometry} introduces $\alpha$, $\eta$ and $\aav$ and their geometrical and acoustic interpretation. Section~\ref{sec:families} presents the critical profiles and numerical thresholds, including a one-parameter fit and a three-parameter calibration. Section~\ref{sec:spectra} computes the shape parameters of representative profiles associated with the power spectrum. Section~\ref{sec:conclusions} presents our discussion and conclusions. Appendices~\ref{app:green}--\ref*{app:monochromatic} collect the technical details. Throughout we use $c=G=1$.

\par\smallskip
\begingroup
\setlength{\fboxsep}{3pt}
\noindent
\colorbox{black!5}{%
  \parbox{\dimexpr\columnwidth-2\fboxsep\relax}{%
    \textbf{Summary of the key relations:}
The real-space representation~\eqref{eq:Green} connects
the initial profile geometry to its linear acoustic response.
The parameters $\alpha$, $\eta$ and $\aav$, defined
in Eqs.~\eqref{eq:alpha_work}, \eqref{eq:eta_work}
and~\eqref{eq:alphaav_definition}, respectively,
characterize the local compaction peak, its contrast
with the interior mean and the profile beyond the
ordinary maximum; Eqs.~\eqref{eq:acoustic_eta_work}
and~\eqref{eq:alphaav_acoustic} express their
complementary acoustic meanings.
The peak thresholds $\delta_c$ depend mainly on $\alpha$, while
Eq.~\eqref{eq:criticalmean_work} explains how similar
peak thresholds can coexist with different critical
interior means.
The compact fit~\eqref{eq:smooth_alpha_fit} provides
an accurate one-parameter reference, while
calibration~\eqref{eq:predicted_threshold} reduces residual
family dependence using the additional geometrical
information.
  }%
}
\par
\endgroup
\smallskip

\section{The starting point}\label{sec:start}
\noindent For adiabatic perturbations of a perfect radiation fluid without anisotropic stress, we use conformal time $\tau$ and the longitudinal-gauge metric in the conventions of~\cite{Malik:2008im},
\begin{equation}
    \dd s^2=a^2[-(1+2\Psi)\dd\tau^2+(1-2\Psi)\dd\mathbf x^2],
    \label{eq:longitudinalmetric}
    \end{equation}
with curvature perturbations
\begin{equation}
\zeta=-\psi_{\delta\rho},\qquad \Rc=\psi_{\rm com},
\end{equation}
on uniform-density and comoving slices, respectively. A prime denotes differentiation with respect to $\tau$. In radiation domination $w=c_s^2=1/3$ and $\Hc=aH=1/\tau$, where $H$ is the background Hubble rate in cosmic time. We define the sound-horizon radius
\begin{equation}
\ell\equiv c_s\tau=\tau/\sqrt3 .
\label{eq:soundhorizon}
\end{equation}
The growing mode of the linear potential is
\begin{equation}
\Psi(k,\tau)=T(k\ell)\,\Psi_p(k),\quad
\text{with}\quad \Psi_p=-\tfrac23\zeta_p,
\end{equation}
where $\zeta_p$ is the primordial (super-horizon) value of $\zeta$.
In radiation domination the linear transfer function of the Newtonian potential reads
\[
T(x)=\frac{3(\sin x-x\cos x)}{x^3},\qquad x=kc_s\tau .
\]
Consider now the normalized step function
\begin{equation}
W(\mathbf y;\ell)=\frac{3}{4\pi \ell^3}\,\Theta\big(\ell-|\mathbf y|\big),\qquad \int\dd^3y\,W=1 .
\label{eq:W}
\end{equation}
Its Fourier transform is
\begin{align}
\int\dd^3y\,e^{-i\mathbf k\cdot\mathbf y}\,W&=\frac{3}{\ell^3}\int_0^\ell\dd y\,y^2\,\frac{\sin ky}{ky}\nonumber\\
&=\frac{3(\sin k\ell-k\ell\cos k\ell)}{(k\ell)^3}=T(k\ell).
\label{eq:FT}
\end{align}
Since a product in Fourier space is a convolution in real space, we obtain
\begin{equation}
\Psi(\mathbf x,\tau)=\int\dd^3y\,W(\mathbf x-\mathbf y;c_s\tau)\,\Psi_p(\mathbf y).
\label{eq:Green}
\end{equation}
Appendix~\ref{app:green} checks directly in real space that this kernel solves the radiation-era equation for the potential. Uniform weighting inside the sound cone is a special property of radiation. Its vanishing stress-energy trace sets $a''=0$ in the flat FLRW background, removing the curvature term from the acoustic wave equation for $a\Rc$; the relation between $\Rc$ and $\Psi$ then gives the uniform volume mean. Appendix~\ref{app:green} derives the acoustic kernel for a general constant equation of state with $0<w\le1$, while the acoustic reconstruction below uses the radiation kernel.

This is the simple, but fundamental, relation we build on. Two remarks are in order here. First, $W$ is the linear Green's function for the regular growing mode in the radiation era, and it has compact support inside the sound cone $|\mathbf x-\mathbf y|\le c_s\tau$. Second, the slow UV tail $T\simeq-3\cos x/x^2$ is simply the Fourier signature of the sharp edge of the sphere.

\section{Everything is a spherical average}\label{sec:average}

\noindent For any scalar field $X$, let $q$ be the radial variable defining the averaging spheres about a fixed centre, and $X_\partial(q)$ its average on their boundary. For a spherically symmetric profile, $X_\partial(q)=X(q)$. The normalized interior average with radial weight $q^2\dd q$ is
\begin{equation}
\langle X\rangle_q=\frac3{q^3}\int_0^q X_\partial(u)u^2\dd u.
\label{eq:generalaverage}
\end{equation}
Differentiating the integral and its normalization gives
\begin{equation}
\frac{\dd\langle X\rangle_q}{\dd\ln q}
=3\big[X_\partial(q)-\langle X\rangle_q\big].
\label{eq:averageidentity}
\end{equation}
This radial identity holds at arbitrary field amplitude for the specified measure. In a spherical geometry it also applies to an areal-radius-weighted mean on a fixed slice, with $q=R$. For the radiation acoustic solution we apply the averaging to the primordial curvature field $X=\zeta_p$, with $q=\ell=c_s\tau$ in the Euclidean background geometry. Equation~\eqref{eq:Green} then gives
\begin{equation}
\Psi=-\tfrac23\Ba,
\end{equation}
where
\begin{equation}
\Ba(\mathbf x;\tau)=\int\dd^3y\,W(\mathbf x-\mathbf y;c_s\tau)\,\zeta_p(\mathbf y)
\end{equation}
is the volume average of $\zeta_p$. Let
\begin{equation}
\Ma(\mathbf x;\tau)=\frac{1}{4\pi \ell^2}\oint_{|\mathbf y-\mathbf x|=c_s\tau}\zeta_p(\mathbf y)\,\dd^2\Sigma
\end{equation}
be the corresponding boundary average. We regard $\Ma$ and $\Ba$ as functions of the point $\mathbf x$ and of the radius $\ell=c_s\tau$: $\partial_\ell$ is taken at fixed $\mathbf x$ and $\nabla^2$ acts on $\mathbf x$ at fixed $\ell$. Spatial derivatives display their differentiation coordinate explicitly. Three elementary identities will be useful in the following,
\begin{gather}
\ell\,\partial_\ell \Ba=3(\Ma-\Ba),\qquad \nabla^2\Ba=\frac3\ell\,\partial_\ell \Ma,\nonumber\\
\nabla^2\Ma=\partial_\ell ^2\Ma+\frac2\ell\,\partial_\ell \Ma .\label{eq:id}
\end{gather}
The first is the radial averaging identity applied to $\zeta_p$: the derivative of the normalization $3/(4\pi\ell^3)$ gives $-3\Ba$, the moving boundary gives $3\Ma$. The second is Gauss's theorem. The third is the Euler--Poisson--Darboux equation for spherical means~\cite{John:1955}. All three are exact identities for the Euclidean averages; the second and the third use the Euclidean Laplacian acting on the centre of the averaging spheres.

The evolving radiation perturbations follow by applying the linear field equations to these averages. We combine them with three exact linear relations, valid on all scales~\cite{Lyth:1998xn},
\begin{align}
\Rc&=\Psi+\frac{2\rho}{3(\rho+p)}\Big(\frac{\Psi'}{\Hc}+\Psi\Big),\label{eq:R}\\
\zeta+\Rc&=\frac{\delta\rho_{\rm com}}{3(\rho+p)}=\frac{2\rho}{9(\rho+p)}\,\frac{\nabla^2\Psi}{\Hc^2},\label{eq:Poisson}\\
\zeta'&=-\Sigma_V ,\qquad
\Sigma_V\equiv\frac13\nabla^2v_L. \label{eq:zetaprime}
\end{align}
The last one holds for adiabatic perturbations, and $\Sigma_V$ is one third of the scalar divergence of the longitudinal-gauge fluid velocity~\cite{Malik:2008im}.
Since $\Psi_p$ is time independent and the kernel~\eqref{eq:W} depends on time only through its radius, $\Psi$ depends on $\tau$ only through $\ell=c_s\tau$. With $\Hc=1/\tau$ this gives $\Psi'/\Hc=\tau\partial_\tau\Psi=\ell\partial_\ell \Psi$. In radiation domination we then obtain
\begin{equation}
\begin{gathered}
\Rc=-\Ma,\qquad \zeta=\Ma-\ell\,\partial_\ell\Ma,\\[3pt]
\frac{\delta\rho_{\rm com}}{\rho}=-4\ell\,\partial_\ell\Ma.
\end{gathered}
\label{eq:fields}
\end{equation}
The potential and the comoving curvature are, respectively, volume and surface averages, while the comoving density contrast measures how fast the surface average changes with radius.
Equations~\eqref{eq:fields} are exact in linear theory, at every point and at every time.

\section{Linear acoustic response}\label{sec:linearresponse}

\subsection{Fluid velocity}\label{sec:velocity}
\noindent As an overdensity evolves through horizon entry, pressure gradients compete with gravity, and the locally positively curved region may eventually stop expanding and recollapse~\cite{Sasaki:2018dmp}. In spherical symmetry we use the comoving orthogonal Misner--Sharp metric
\begin{equation}
\dd s^2=-A^2\dd t^2+B^2\dd r^2+R^2\dd\Omega^2.
\label{eq:MSmetric}
\end{equation}
Here $r$ labels comoving shells and $t$ is normalized to cosmic time in the asymptotic background. Define
\begin{equation}
\begin{gathered}
D_t\equiv A^{-1}\partial_t,\qquad D_r\equiv B^{-1}\partial_r,\\
U\equiv D_tR,\qquad \Gamma\equiv D_rR.
\end{gathered}
\label{eq:MSdefinitions}
\end{equation}
Thus $U$ is the proper-time variation of the areal radius along a fluid shell, and $\Gamma$ its variation with proper radial distance on the comoving slice. The Misner--Sharp mass is defined geometrically by~\cite{Misner:1964je}
\begin{equation}
M\equiv\frac R2\left(1-\nabla_\mu R\nabla^\mu R\right),
\end{equation}
which gives the constraint
\begin{equation}
\Gamma^2=1+U^2-\frac{2M}{R}.
\label{eq:MSconstraintmain}
\end{equation}
Appendix~\ref{app:MS} collects the exact field equations and Appendix~\ref{app:volumemeasures} derives the mass and compaction averages. The mass evolution law gives
\begin{equation}
D_t\!\left(\frac{2M}{R}\right)
=-U\left(8\pi pR+\frac{2M}{R^2}\right),
\label{eq:massgrowth}
\end{equation}
so that, for positive mass and pressure, the ratio $2M/R$ grows along a contracting shell, $U<0$. A fluid shell turns around when $U=0$, passing from expansion to contraction. The background value is $2M_b/R=H^2R^2$. A future marginally trapped sphere on an outward regular branch satisfies $2M/R=1$ and $U=-\Gamma<0$.

Having fixed these exact kinematical definitions, we now reconstruct the fluid motion to first order in the perturbation amplitude. The transformation from longitudinal to comoving slicing gives
$\Rc=\Psi-\Hc v_L$~\cite{Malik:2008im}.
Together with the definition in Eq.~\eqref{eq:zetaprime}, this implies
\begin{equation}
\frac{\Sigma_V}{\Hc}
=\frac{\nabla^2(\Psi-\Rc)}{3\Hc^2}.
\label{eq:velocitycurvature}
\end{equation}
Eliminating $\Rc$ through Eq.~\eqref{eq:Poisson}, we obtain
\begin{equation}
\frac{\Sigma_V}{\Hc}=\frac{\nabla^2}{3\Hc^2}(\zeta+\Psi)-\frac{2\rho}{27(\rho+p)}\left(\frac{\nabla^2}{\Hc^2}\right)^2\Psi .
\label{eq:shear}
\end{equation}
Equation~\eqref{eq:Poisson} shows that $\nabla^2\zeta$ itself contains a $\nabla^4\Psi$ term, which cancels the last term, so that
\begin{equation}
\frac{\Sigma_V}{\Hc}=\ell^2\Big(\partial_\ell ^2\Ma+\frac2\ell\,\partial_\ell \Ma\Big)-\frac23\,\ell^2\,\frac3\ell\,\partial_\ell \Ma=\ell^2\,\partial_\ell ^2\Ma .
\end{equation}
The term $+2\ell\,\partial_\ell \Ma$ coming from the surface average, i.e.\ from $-\Rc$, cancels the term $-2\ell\,\partial_\ell \Ma$ coming from the volume average, i.e.\ from $\Psi$. Hence
\begin{equation}
\frac{\zeta'}{\Hc}=-\,\ell^2\,\partial_\ell ^2\Ma(\mathbf x;\ell)\Big|_{\ell=c_s\tau} .
\label{eq:master}
\end{equation}
Equivalently, differentiating $\zeta=\Ma-\ell\,\partial_\ell \Ma$ with respect to time gives $\zeta'=-c_s\,\ell\,\partial_\ell ^2\Ma$.

To relate Eq.~\eqref{eq:master} to the comoving motion, we expand the Misner--Sharp metric at first order in amplitude,
\begin{equation}
A=1+\delta A,\quad B=a(1+\delta B),\quad R=ar(1+\delta R).
\label{eq:linearMS}
\end{equation}
Here $\delta A$, $\delta B$ and $\delta R$ are dimensionless relative perturbations, whose first-order evolution retains the full wavelength dependence. The definition of $U$ gives
\begin{equation}
\frac{U}{HR}=1-\delta A+\frac{\delta R'}{\Hc}.
\label{eq:Ulinear}
\end{equation}
The lapse term $-\delta A$ converts the coordinate-time rate to proper time, while $\delta R'/\Hc$ describes the evolution of the fractional areal-radius perturbation along a fixed comoving shell.
On comoving orthogonal slices, the scalar part of the linear spatial metric is~\cite{Malik:2008im}
\begin{equation}
g_{ij}=a^2\left[(1-2\Rc)\delta_{ij}+2\partial_i\partial_jE\right],
\label{eq:spatialE}
\end{equation}
where $E$ is the scalar spatial deformation potential.
Comparing the radial and angular components with
Eq.~\eqref{eq:linearMS} determines $\delta B$ and $\delta R$.
The comoving momentum constraint determines $\delta A$,
while the transformation to comoving spatial coordinates
gives $E'=v_L$. Together, these relations read
\begin{equation}
\begin{gathered}
\delta B=-\Rc+E_{,rr},\qquad \delta R=-\Rc+\frac{E_{,r}}r,\\
\delta A=-\frac{\Rc'}{\Hc},\qquad E'=v_L,
\end{gathered}
\end{equation}
where $u_L^i=a^{-1}\partial^iv_L$ defines the
longitudinal-gauge velocity potential.
Substituting these relations into Eq.~\eqref{eq:Ulinear},
the terms proportional to $\Rc'$ cancel between the lapse
and the areal-radius perturbation, yielding
\begin{equation}
\frac{U}{HR}=1+\frac{\partial_r v_L}{\Hc r}.
\label{eq:shellrate}
\end{equation}
At a regular centre both $U$ and $R$ vanish, but their
regular radial expansions contain a common factor of $r$,
which cancels in the ratio $U/R$.
This ratio approaches the local isotropic expansion rate,
while $U/(HR)$ gives its value normalized to the
background Hubble parameter. Spatial regularity and the adiabatic continuity equation give
\begin{equation*}
\lim_{r\to0}\frac{\partial_rv_L}{r}=\frac13\nabla^2v_L(0,\tau),
\qquad \zeta'=-\frac13\nabla^2v_L,
\end{equation*}
and the central rate is
\begin{equation}
\lim_{r\to0}\frac{U}{HR}=1-\frac{\zeta'(0,\tau)}{\Hc}
=1+\ell^2\partial_\ell^2\Ma(0;\ell).
\label{eq:centralrate}
\end{equation}
This is the relation that, below, will connect the fluid motion to the interior mean of the initial compaction. Appendix~\ref{app:expansionscalar} rederives it starting from the longitudinal gauge and transforming to comoving slices.

On super-horizon scales the growing-mode solution reads $R\simeq ar(1+\zeta_p)$ in the isotropic initial parametrization, at leading order in gradients and first order in amplitude~\cite{Polnarev:2006aa,Harada:2015yda}, while $\zeta_p$ remains frozen. 

Through horizon entry the fractional areal-radius perturbation, given by $\delta R=-\Rc+E_{,r}/r$, is determined by the comoving spatial metric, while $\zeta$ is the curvature on uniform-density slices. From Eq.~\eqref{eq:Poisson}, the two curvature variables
satisfy $\zeta+\Rc=\delta\rho_{\rm com}/[3(\rho+p)]$. This difference is suppressed at leading gradient order, but it is of the same order as the first non-vanishing time evolution of the curvature; the lapse and spatial-deformation terms in Eq.~\eqref{eq:Ulinear} account for it in the comoving areal rate.

The spherical averages also give the velocity on a finite shell. The longitudinal momentum constraint in radiation domination yields
\begin{equation}
v_L=\frac{\tau}{3}\left(\Ba+\ell\,\partial_\ell\Ba\right),
\label{eq:velocityaverage}
\end{equation}
and hence, for a spherical profile,
\begin{equation}
\frac{U}{HR}=1+\frac{\ell^2}{r}\partial_r
\left[\Ba(r;\ell)+\ell\,\partial_\ell\Ba(r;\ell)\right].
\label{eq:finiteacousticrate}
\end{equation}
Here $r$ is the fixed comoving shell label.
The background radial coordinate used to evaluate the
spherical averages differs from it by a first-order
displacement, whose effect on the first-order acoustic
correction is therefore of second order, as shown in Appendix~\ref{app:comovingmotion}.

\subsection{Gaussian profile}\label{sec:gaussian}
\begin{figure*}[!t]
\centering\includegraphics[width=.94\textwidth]{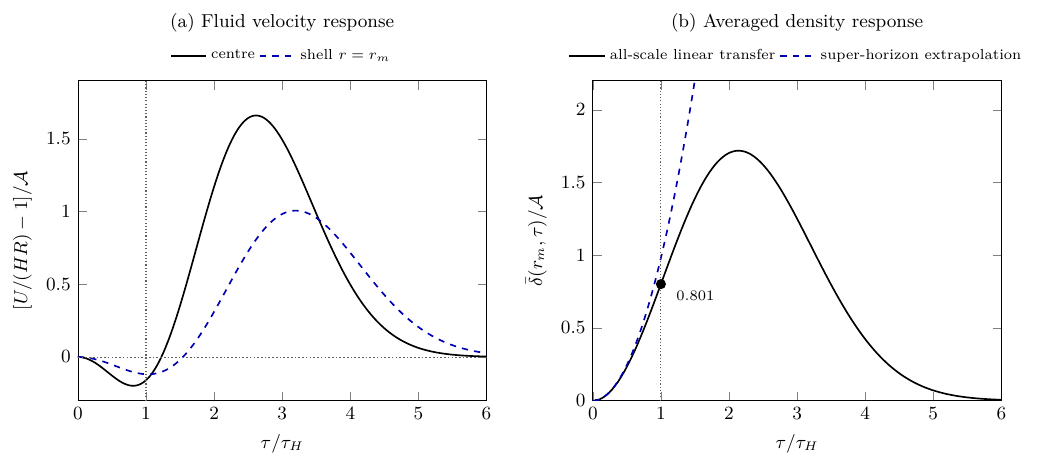}
\caption{Gaussian profile $\zeta_p=\mathcal A e^{-r^2/(2\sigmag^2)}$ in radiation domination. \textbf{Left panel:} fluid-velocity response $[U/(HR)-1]/\mathcal A$ at the centre (solid), Eq.~\eqref{eq:gaussrate}, and on the fixed shell $r_m=\sqrt2\sigmag$ (dashed), Eq.~\eqref{eq:finiteacousticrate}. The shell label is fixed at its initial value and does not track the evolving compaction maximum. The horizontal zero is the background expansion rate: negative and positive values indicate slower and faster expansion, respectively. \textbf{Right panel:} comoving density contrast per unit primordial amplitude averaged over $L=r_m$. The exact linear result, Eq.~\eqref{eq:dbar} (solid), is compared with the super-horizon extrapolation (dashed). The dot marks horizon re-entry, $\tau_H=r_m$, where $\bar\delta/\mathcal A\simeq0.8$. Both panels use $\tau/\tau_H$ with $\tau_H=r_m$; the vertical dotted lines mark Hubble-horizon crossing.}
\label{fig:1}
\end{figure*}
\noindent As an example, take a Gaussian peak in coordinate space,
\begin{equation}
\zeta_p=\mathcal A e^{-|\mathbf y|^2/(2\sigmag^2)},
\end{equation}
and evaluate at the centre $\mathbf x=0$, where $\Ma(0;\ell)=\zeta_p(\ell)$. Defining $s\equiv(c_s\tau/\sigmag)^2$,
Eq.~\eqref{eq:master} gives
\begin{equation}
\frac{\zeta'}{\Hc}=-\mathcal A g(s),\qquad
 g(s)=s(s-1)e^{-s/2},
\label{eq:gauss}
\end{equation}
and the central comoving rate is
\begin{equation}
\lim_{r\to0}\frac{U}{HR}=1+\mathcal A g(s).
\label{eq:gaussrate}
\end{equation}
For $\mathcal A>0$, a negative response $[U/(HR)-1]/\mathcal A$ means that the fluid expands more slowly than the background; a positive one instead means that the fluid expands faster. Initially $g<0$: gravity slows the expansion down. The correction changes sign at $s=1$, when the sound front reaches the inflection point of the primordial profile, and becomes positive afterwards. Notice that the zero crossing corresponds to $U=HR$, not to turnaround; the latter, $U=0$, would require $[U/(HR)-1]/\mathcal A=-1/\mathcal A$.

The extrema of $g$ solve 
\[
\dd g/\dd s=-\tfrac12e^{-s/2}(s^2-5s+2)=0,
\] 
that is $s_\pm=(5\pm\sqrt{17})/2$, with the maximum at $s_+$, corresponding to $c_s\tau_*\simeq2.14\sigmag$, while the central rate~\eqref{eq:gaussrate} has its minimum at $s_-$, where $g(s_-)\simeq-0.2$. The maximal fractional reduction of the background expansion rate is therefore $-\mathcal A g(s_-)\simeq0.2\mathcal A$. Extrapolating $\min[U/(HR)]\simeq1-0.198\mathcal A$ to zero would give the formal amplitude $\mathcal A_{\rm extr}=-1/g(s_-)\simeq5.1$.

How does this compare with the simulations? For the same Gaussian assigned in $\zeta_p$, the critical value of the initial compaction at its maximum is $\delta_c\simeq0.55$~\cite{Musco:2018rwt,Young:2019nonlinear}. The non-linear growing-mode geometry gives
\begingroup
\begin{equation}
\begin{gathered}
\delta_c=\frac23\frac{2\mathcal A_c}{e}
\left(2-\frac{2\mathcal A_c}{e}\right),\\
\mathcal A_c=\frac e2\left[1-\sqrt{1-\frac32\delta_c}\right]\simeq0.8.
\end{gathered}
\label{eq:gaussian_threshold_map}
\end{equation}
\endgroup
At the numerical critical amplitude, $\mathcal A_c\simeq0.8$, the linear solution still gives $\min[U/(HR)]\simeq0.84$, illustrating the importance of non-linear evolution to describe the turnaround.

Figure~\ref{fig:1} compares the acoustic response per unit amplitude at the centre with Eq.~\eqref{eq:finiteacousticrate} evaluated on the shell $r_m=\sqrt2\sigmag$, corresponding to the maximum of the initial linear compaction profile. The label $r_m$ is held fixed, while the areal radius $R(t,r_m)$ evolves. Both panels use the same background time $\tau/\tau_H$, with $\tau_H=r_m$ and $\ell/\sigmag=\sqrt{2/3}\,\tau/\tau_H$; the vertical dotted lines therefore mark the same Hubble-horizon crossing, $\tau/\tau_H=1$. The sound horizon reaches $r_m$ later, at $\tau/\tau_H=\sqrt3$.

We now compute the averaged density contrast as a function of $\mathcal A$. Following common practice~\cite{Musco:2018rwt,Escriva:2019phb}, we take the scale of the perturbation at the maximum of the compaction function. In linear theory this is $\mathcal C_{\rm lin}(r)=-\tfrac43r\partial_r\zeta_p(r)$, which peaks at $r_m=\sqrt2\sigmag$. Horizon re-entry is defined by $\Hc r_m=1$, i.e.\ $\tau_H=r_m$.
Let $L$ denote the fixed background comoving averaging radius.
The quantity we want is the comoving density contrast averaged over the sphere of radius $L=r_m$ around the peak, which reads
\begin{equation}
\bar\delta(L,\tau)=\frac{3}{4\pi L^3}\int_{|\mathbf x|\le L}\frac{\delta\rho_{\rm com}}{\rho}\,\dd^3x=-4\,\ell\,\partial_\ell \langle \Ma\rangle_L.
\end{equation}
Here we used Eq.~\eqref{eq:fields} and the fact that $\ell=c_s\tau$ does not depend on $\mathbf x$, so that the derivative commutes with the average, and
\begin{equation}
\begin{split}\langle \Ma\rangle_L(\ell)&=\frac{3}{4\pi L^3}\int_{|\mathbf x|\le L}\Ma(\mathbf x;\ell)\,\dd^3x\\&=\frac{3}{L^3}\int_0^L
\Ma(r;\ell)\,r^2\,\dd r.\end{split}
\end{equation}
is the volume average, over the points $\mathbf x$ within $L$ of the peak, of the surface averages $\Ma(\mathbf x;\ell)$. Knowing $\Ma$ at the centre is therefore not enough: we need it at every point inside the sphere. For a point at distance $r=|\mathbf x|$ from the centre
of the peak, the sphere of radius $\ell$ intersects
the Gaussian asymmetrically. With $\xicos$ the cosine of the angle between $\mathbf y-\mathbf x$ and $\mathbf x$, so that $|\mathbf y|^2=r^2+\ell^2+2r\ell\xicos$, the angular average gives
\begin{equation}
\begin{split}\Ma(r;\ell)&=\frac{\mathcal A}{2}\int_{-1}^{1}\dd\xicos\;e^{-(r^2+\ell^2+2r\ell\xicos)/2\sigmag^2}\\&=\mathcal A\,e^{-(r^2+\ell^2)/2\sigmag^2}\,\frac{\sinh(r\ell/\sigmag^2)}{r\ell/\sigmag^2},\end{split}
\end{equation}
which reduces to $\zeta_p(\ell)$ for $r\to0$. Inserting it in $\langle \Ma\rangle_L$, the integral over $r$ is elementary: writing $\sinh$ as a difference of exponentials, it gives Gaussians and error functions of $(L\pm \ell)/\sqrt2\sigmag$. When the derivative $-4\ell\,\partial_\ell $ is taken, all the error functions cancel, and we find the exact result
\begin{equation}
\bar\delta(L,\tau)=\frac{6\mathcal A\sigmag^3}{L^3}\left[\frac{L}{\sigmag}\,(E_-+E_+)-\frac{\sigmag}{\ell}\,(E_--E_+)\right],
\label{eq:dbar}
\end{equation}
with $E_\mp=e^{-(L\mp \ell)^2/2\sigmag^2}$.
For $\ell\to0$, 
\[
\bar\delta(L,\tau)\simeq(\tau/L)^2\,\mathcal C_{\rm lin}(L)\,[1+(L^2-5\sigmag^2)\tau^2/30\sigmag^4],
\] 
where $\mathcal C_{\rm lin}$ is the linear compaction function on super-horizon scales: the leading term is the familiar super-horizon growth.
The same result follows more quickly in Fourier space, where the double average factorizes,
\begin{align}
\bar\delta(L,\tau)&=\int\frac{\dd^3k}{(2\pi)^3}\,\hat\zeta_p(k)\;4k\ell\,j_1(k\ell)\;T(kL), \\
\hat\zeta_p(k)&=\mathcal A(2\pi)^{3/2}\sigmag^3
e^{-k^2\sigmag^2/2}.\nonumber
\end{align}
Here $4k\ell\,j_1(k\ell)=-4\ell\,\partial_\ell j_0(k\ell)$
is the Fourier multiplier relating $\hat\zeta_p(k)$
to the comoving density contrast, while $T(kL)$ is
the Fourier transform of the spherical averaging
window~\eqref{eq:W}.

At $L=r_m$ and $\ell=c_s\tau_H=\sqrt{2/3}\,\sigmag$ the exponents become $(L\mp \ell)^2/2\sigmag^2=4/3\mp2/\sqrt3$, and Eq.~\eqref{eq:dbar} gives
\begin{equation}
\bar\delta(r_m,\tau_H)=3e^{-4/3}\Big[2\cosh\tfrac{2}{\sqrt3}-\sqrt3\sinh\tfrac{2}{\sqrt3}\Big]\mathcal A\simeq0.8\,\mathcal A .
\end{equation}
The coefficient is specific to the Gaussian profile and the choice $L=r_m$, while its independence of $\sigmag$ reflects the scale invariance of the radiation-era solution. The right panel of Fig.~\ref{fig:1} shows $\bar\delta(r_m,\tau)/\mathcal A$ as a function of time.
The physical picture is clear: the expansion first slows down, then the fluid responds acoustically and expands faster than the background; correspondingly, the averaged overdensity departs from its super-horizon growth and eventually decreases. This is the acoustic dispersion of the initial perturbation.

\subsection{Compaction averages}\label{sec:integrated}

\noindent For a general spherical profile, the acoustic response can be written in terms of the compaction function and its interior mean. Let $r$ be the background comoving radius of the primordial profile. The linear compaction and its interior average are
\begin{equation}
\Cc_{\rm lin}(r)=-\frac43r\,\partial_r\zeta_p(r),\qquad
\Cb_{\rm lin}(r)=\frac3{r^3}\int_0^r\Cc_{\rm lin}(u)u^2\dd u.
\label{eq:FLdefinition}
\end{equation}


\noindent
Using Eqs.~\eqref{eq:generalaverage}--\eqref{eq:averageidentity} and integrating by parts gives
\begin{equation}
\Cb_{\rm lin}(r)=4[\Ba(0;r)-\zeta_p(r)]
=-\frac43r\,\partial_r\Ba(0;r).
\label{eq:bridge}
\end{equation}
When the sound horizon reaches the primordial radius $r$, setting $r=\ell=c_s\tau$ gives $\Cb_{\rm lin}(\ell)=2\ell\partial_\ell\Psi(0,\tau)$. In other words, the interior compaction average measures the scale dependence, and hence the time variation, of the central linear potential.

One more derivative expresses the central fluid-velocity response through the interior compaction mean. The averaging identity gives $\Cc_{\rm lin}=\Cb_{\rm lin}+r\partial_r\Cb_{\rm lin}/3$, and therefore
\begin{equation}
r^2\partial_r^2\zeta_p=\frac34 \left[ \Cb_{\rm lin}-r\partial_r\Cb_{\rm lin}-\frac13r^2\partial_r^2\Cb_{\rm lin} \right].
\end{equation}
Since $\Ma(0;r)=\zeta_p(r)$ for a spherical profile, Eq.~\eqref{eq:centralrate} becomes
\begin{equation}
\lim_{r\to0}\frac{U}{HR}
=1+\frac34\Big[\Cb_{\rm lin}-q\partial_{q}\Cb_{\rm lin}
-\frac13q^2\partial_{q}^2\Cb_{\rm lin}\Big]_{q=\ell}.
\label{eq:rateFL}
\end{equation}
Here $q=\ell(\tau)$ identifies the radius sampled on the initial profile, while the fluid response is evaluated at the centre. The central fluid-velocity response is thus fixed by the height, slope and curvature of the initial interior mean.

\section{Geometrical and acoustic description}\label{sec:geometry}
\noindent The acoustic calculation above uses the weak-amplitude initial profile. To compare with collapse simulations, we specify the same growing-mode initial geometry at leading order in the gradient expansion, now retaining the non-linear amplitude. Here we allow a constant equation of state $p=w\rho$, with $-1<w\le1$; the spatial averaging identities below are independent of this choice. We specialize the acoustic response to $w=1/3$ in Sec.~\ref{sec:acousticinterpretation}.

\subsection{Geometrical relations}
\noindent Let $\tilde{r}$ be the comoving coordinate of the curvature profile $K(\rr)$ and $r$ the isotropic comoving coordinate of $\zeta_p$. On the outward Type-I branch,
\begin{equation}
\begin{gathered}
\tilde{r}=r e^{\zeta_p(r)},\quad\quad \Phi=-r\zeta_{p,r},\\
J=1-\Phi=\sqrt{1-\Kr\tilde{r}^2}>0.
\label{eq:initialmap_work}
\end{gathered}
\end{equation}
The compaction $\Cc$ compares the Misner--Sharp mass with the background mass within the same areal radius. Its initial growing-mode value and interior average are
\begin{align}
\Cc(\tilde{r})&=\frac{2(M-M_b)}R=\frac{3(1+w)}{5+3w}K(\tilde{r})\tilde{r}^2,
\label{eq:initialC_work}\\
\Cb(\tilde{r})&=\frac3{\tilde{r}^3}\int_0^{\tilde{r}}\Cc(s)s^2\dd s.
\label{eq:initialmean_work}
\end{align}
The average uses the areal-radius measure $R^2\dd R$, with $R=a\tilde{r}$ at this order (Appendix~\ref{app:volumemeasures}). The prefactor in Eq.~\eqref{eq:initialC_work} follows from the growing-mode solution~\cite{Musco:2018rwt,Harada:2015yda} and equals $2/3$ for radiation. The initial compaction obeys $\Cc\le3(1+w)/(5+3w)$, with equality only at the limiting surface $J=0$.

Let $\delta=(\rho-\rho_b)/\rho_b$ be the local density contrast and $\delta_M\equiv\Delta M/M_b$ the enclosed mass contrast, with $\Delta M=M-M_b$. At leading gradient order the latter is the spherical mean of the former,
\begin{equation}
\delta_M(t,\tilde r)=\frac3{\tilde r^3}\int_0^{\tilde r}\delta(t,s)s^2\dd s.
\label{eq:masscontrast_average}
\end{equation}
The radial averaging identity~\eqref{eq:averageidentity} therefore applies to both the compaction and the density contrast:
\begin{align}
\Cc&=\Cb+\frac{\tilde{r}}3\partial_{\tilde{r}}\Cb,
\label{eq:compaction_mean_radial}\\
\delta&=\delta_M+\frac{\tilde r}{3}\partial_{\tilde r}\delta_M.
\label{eq:density_mass_radial}
\end{align}
The definition~\eqref{eq:initialC_work} gives the first relation below, and substituting it into Eq.~\eqref{eq:density_mass_radial} gives the second:
\begin{equation}
\delta_M=\frac{\Cc}{(aH\tilde r)^2},\quad
\delta=\frac{\Cc+\tilde r\partial_{\tilde r}\Cc}{3(aH\tilde r)^2}.
\label{eq:initial_densities_geometry}
\end{equation}
Here $aH\tilde r=R_b/H^{-1}$, with $R_b(t,\tilde r)=a(t)\tilde r$ the background areal radius. By the Friedmann equation its square equals $2M_b(R_b)/R_b$, so at this order it converts the fractional mass excess $\Delta M/M_b$ into the compaction $2\Delta M/R$. Going from $\delta$ to $\Cb$ therefore involves two spherical averages separated by this geometrical factor,
\begin{equation*}
\delta\xrightarrow{\text{average}}\delta_M
\xrightarrow{\times(aH\tilde r)^2}\Cc
\xrightarrow{\text{average}}\Cb.
\end{equation*}
Inverting the averages through Eqs.~\eqref{eq:compaction_mean_radial} and~\eqref{eq:density_mass_radial} yields
\begin{equation}
\boxed{\delta(t,\tilde r)=
\frac{1}{3(aH\tilde r)^2}\left( \Cb+\frac53\tilde r\partial_{\tilde r}\Cb+\frac13\tilde r^2\partial_{\tilde r}^2\Cb \right)}
\label{eq:density_from_mean}
\end{equation}
The coefficients follow from the two inverse spherical averages and the differentiation of the radial factor; including the overall factor, they sum to unity at horizon crossing, $aH\tilde r=1$. This relation holds for an arbitrary regular initial profile at the stated gradient order, making the hierarchy explicit: one derivative of $\Cb$ gives the compaction, while two derivatives give the local density.

\subsection{Shape parameters}\label{sec:shapeparameters}
\noindent
Let $\tilde{r}_m$ locate the dominant positive compaction maximum. Evaluating radial derivatives there, we use the well-known peak-curvature parameter $\alpha$~\cite{Musco:2018rwt,Escriva:2019phb,Musco:2020jjb} and introduce the interior-contrast parameter $\eta$:
\begin{align}
\alpha&=-\frac{\tilde{r}_m^2\partial_{\tilde{r}}^2\Cc(\tilde{r}_m)}{4\Cc(\tilde{r}_m)},
\label{eq:alpha_work}\\
\eta&=\frac{\tilde{r}_m\partial_{\tilde{r}}\Cb(\tilde{r}_m)}{\Cb(\tilde{r}_m)}
=3\left[\frac{\Cc(\tilde{r}_m)}{\Cb(\tilde{r}_m)}-1\right].
\label{eq:eta_work}
\end{align}
For a regular profile with positive interior mean and a maximum dominating the interior, $\alpha\geq0$ and $\eta>0$: $\eta=0$ would require a positive compaction constant throughout the interior, which is incompatible with the central condition $\Cc(0)=0$. For a density contrast decreasing monotonically from the centre,
$K(\tilde r)\ge K(\tilde r_m)$ throughout the interior, implying
$\Cb(\tilde r_m)/\Cc(\tilde r_m)\ge3/5$ and hence $\eta\le2$.
Values $\eta>2$ therefore exclude such a monotonic behaviour.

\begin{figure*}[!t]
\centering\includegraphics[width=.94\textwidth]{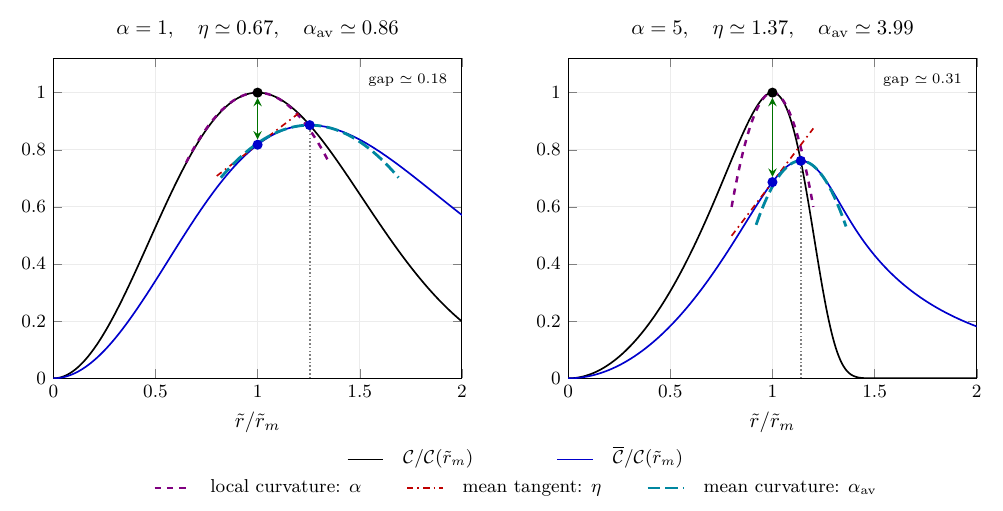}
\caption{Geometrical meaning of $\alpha$, $\eta$ and $\aav$ in two illustrative initial profiles. The compaction (black) and its interior mean (blue) are normalized by the same peak compaction. The purple dashed parabola is the local curvature at $\tilde{r}_m$, $\Cc/\Cc(\tilde{r}_m)\simeq1-2\alpha(\tilde{r}/\tilde{r}_m-1)^2$; it matches the peak height and curvature, and departures from it reflect higher radial derivatives, which $\alpha$ alone does not fix. The red dash-dotted tangent is the logarithmic slope $\eta$ of the mean at $\tilde{r}_m$. The green arrow marks the equivalent peak-to-mean contrast, $\eta=3[\Cc(\tilde{r}_m)/\Cb(\tilde{r}_m)-1]$, with normalized gap $\eta/(3+\eta)$. The grey dotted line marks the maximum of the mean, where the two curves cross. The turquoise long-dashed parabola is the curvature $\aav$ at that maximum, $\Cb(\tilde r)/\Cb(\tilde r_{\rm av})\simeq1-2\aav(\tilde r/\tilde r_{\rm av}-1)^2$. Both parabolas are local quadratic approximations, centered at different radii.}
\label{fig:geometry_work}
\end{figure*}

The two parameters capture complementary properties. The parameter $\alpha$ measures the local curvature of the compaction peak, $\eta$ its contrast with the interior mean. Since the first derivative vanishes at the maximum, $\alpha$ fixes the quadratic term of the Taylor expansion around $\tilde{r}_m$, the parabola in Fig.~\ref{fig:geometry_work}; cubic and higher terms involve further derivatives. The same figure illustrates the peak-to-mean contrast quantified by $\eta$, equivalently expressed as the logarithmic slope of the mean at that radius.

At the ordinary maximum, differentiating Eq.~\eqref{eq:compaction_mean_radial} and using $\partial_{\tilde{r}}\Cc(\tilde{r}_m)=0$ gives
\begin{equation}
\begin{aligned}
\frac{\tilde{r}_m\partial_{\tilde{r}}\Cb(\tilde{r}_m)}{\Cb(\tilde{r}_m)}&=\eta,\\
\frac{\tilde{r}_m^2\partial_{\tilde{r}}^2\Cb(\tilde{r}_m)}{\Cb(\tilde{r}_m)}&=-4\eta,\\
\frac{\tilde{r}_m^3\partial_{\tilde{r}}^3\Cb(\tilde{r}_m)}{4\Cb(\tilde{r}_m)}&=(5-\alpha)\eta-3\alpha.
\end{aligned}
\label{eq:third_work}
\end{equation}
Thus $\eta$ fixes the normalized first and second derivatives of the mean, and adding $\alpha$ fixes the third. Together with the lower derivatives, the third derivative fixes the local density gradient through Eq.~\eqref{eq:density_from_mean}. The next order requires the third derivative of the compaction, i.e.\ the fourth derivative of the mean, and generally brings in independent profile information. Notice that at $\alpha=5$ the normalized third derivative in Eq.~\eqref{eq:third_work} equals $-15$ independently of $\eta$, while the first two still depend on $\eta$.

Substituting the first two relations of Eq.~\eqref{eq:third_work} into Eq.~\eqref{eq:density_from_mean} we get
\begin{equation}
\begin{aligned}
\delta(t,\tilde r_m)
&=\frac{(3+\eta)\Cb(\tilde r_m)}{9(aH\tilde r_m)^2}\\
&=\frac{\Cc(\tilde r_m)}{3(aH\tilde r_m)^2}
=\frac13\delta_M(t,\tilde r_m).
\end{aligned}
\label{eq:ordinary_density_ratio}
\end{equation}
This is the shape-independent relation of~\cite{Musco:2018rwt}: at the compaction maximum the local density excess is one third of its interior mean. This fixed conversion between the two amplitude measures is what makes $\tilde r_m$ a natural common reference radius for different profiles.

The parameters $\alpha$ and $\eta$ describe the ordinary compaction peak and its interior. To describe the profile beyond the peak, we introduce a third parameter, called $\aav$, measuring the curvature at the maximum of the averaged compaction. Let \(\tilde r_{\rm av}\) locate the positive outer maximum of \(\Cb\) associated with the compaction peak. By analogy with \(\alpha\), we define \(\alpha_{\rm av}\geq0\) as
\begin{equation}
\aav=-\frac{\tilde r_{\rm av}^2\partial_{\tilde r}^2\Cb(\tilde r_{\rm av})}{4\Cb(\tilde r_{\rm av})}.
\label{eq:alphaav_definition}
\end{equation}
Differentiating Eq.~\eqref{eq:compaction_mean_radial} at the averaged maximum, where $\partial_{\tilde r}\Cb(\tilde r_{\rm av})=0$, gives
\begin{equation*}
\partial_{\tilde r}\Cc(\tilde r_{\rm av})
=\frac{\tilde r_{\rm av}}3\partial_{\tilde r}^2\Cb(\tilde r_{\rm av}).
\end{equation*}
Since by Eq.~\eqref{eq:compaction_mean_radial} the two heights coincide there, Eq.~\eqref{eq:alphaav_definition} becomes
\begin{equation}
\Cb(\tilde r_{\rm av})=\Cc(\tilde r_{\rm av})
\;\Longrightarrow\;
\aav=-\frac{3\tilde r_{\rm av}\partial_{\tilde r}\Cc(\tilde r_{\rm av})}{4\Cc(\tilde r_{\rm av})}.
\label{eq:alphaav_slope}
\end{equation}
At the dominant compaction peak $\Cc(\tilde r_m)>\Cb(\tilde r_m)$, so by Eq.~\eqref{eq:compaction_mean_radial} the interior mean is still growing there. Its outer maximum therefore lies beyond $\tilde r_m$; for a single-peaked profile it is the unique maximum of $\Cb$. Equation~\eqref{eq:alphaav_slope} tells us that $\aav$ measures the fractional radial decrease of the ordinary compaction at this outer radius, $-\tilde r\partial_{\tilde r}\Cc/\Cc=4\aav/3$. Its evaluation radius is determined by the interior distribution through $\Cb=\Cc$. In Fig.~\ref{fig:geometry_work} this is given by the turquoise parabola centered on the averaged maximum, to be compared with the purple one for $\alpha$ at the ordinary peak.

Evaluating Eq.~\eqref{eq:density_from_mean} at the averaged maximum and using Eq.~\eqref{eq:alphaav_definition} gives
\begin{equation}
\boxed{\frac{\delta(t,\tilde r_{\rm av})}{\delta_M(t,\tilde r_{\rm av})}
=\frac13\left(1-\frac43\aav\right).}
\label{eq:alphaav_density}
\end{equation}
The density ratios~\eqref{eq:ordinary_density_ratio} and~\eqref{eq:alphaav_density} have a direct interpretation in terms of the enclosed mass excess: on a fixed comoving slice using the Misner--Sharp mass equation (see Appendix~\ref{app:volumemeasures}) one obtains $\partial_R\Delta M=4\pi\rho_b\delta R^2$, while $\Delta M=(4\pi/3)\rho_b\delta_M R^3$ , so that
\begin{equation}
\frac{R\partial_R\Delta M}{\Delta M}=3\frac{\delta}{\delta_M}.
\label{eq:mass_excess_slope}
\end{equation}
More generally, on any fixed slice, let $R_m$ and $R_{\rm av}$ denote the two peak locations in areal radius, and define
\[
\aav=-\left.
\frac{R_{\rm av}^2\partial_R^2\Cb}{4\Cb}
\right|_{R=R_{\rm av}}.
\] 
Equations~\eqref{eq:ordinary_density_ratio} and~\eqref{eq:alphaav_density} then become two mass balances,
\begin{equation}
\begin{aligned}
\left.\frac{R\partial_R\Delta M}{\Delta M}\right|_{R_m}&=1,\\
\left.\frac{R\partial_R\Delta M}{\Delta M}\right|_{R_{\rm av}}
&=1-\frac43\aav.
\end{aligned}
\label{eq:mass_excess_two_maxima}
\end{equation}
These are exact spatial identities for the areal-radius averages, and they reduce to the initial-coordinate relations above at leading gradient order, where $R=a\tilde r$. At $R_m$ the relative radial growth of $\Delta M$ exactly balances the factor $1/R$ in $\Cc=2\Delta M/R$. At $R_{\rm av}$, $\aav$ measures how that growth has changed: for positive compaction, the surrounding shells increase the enclosed excess when $\aav<3/4$ and reduce it when $\aav>3/4$.

Consider now a single overdense region surrounded by an underdensity, with outer edge $R_0$ where $\delta$ changes sign and $\Delta M$ reaches its maximum. Equation~\eqref{eq:alphaav_density} places the averaged compaction peak exactly on this edge for $\aav=3/4$. For $\aav<3/4$ ($\aav>3/4$), the peak lies inside (outside) the overdensity.

The normalized parameter definitions and the geometrical identities above are independent of $w$. At fixed shape of $K(\tilde r)$, the overall factor in Eq.~\eqref{eq:initialC_work} cancels from $\alpha$, $\eta$ and $\aav$. As we discuss below, the primordial black hole threshold depends on how this initial geometry evolves through the interplay of gravity and pressure gradients, with the equation of state governing the fluid dynamics and acoustic response.

\subsection{Growing mode solution}\label{sec:growingmode}
\noindent
The same parameters characterize the density and velocity profiles of the initial growing mode solution. To see this, set $x=\tilde r/\tilde r_m$ and write the gradient expansion initial data, when $\epsilon(t)=(aH\tilde r_m)^{-1}\ll1$, in a self-similar form, separating the common time dependence from the spatial information carried by $\alpha$, $\eta$ and $\aav$. For a constant value of $w$, $a(t)\propto t^{2/[3(1+w)]}$, giving $\epsilon^2(t)\propto a^{1+3w}$: this common factor grows for $w>-1/3$, is constant at $w=-1/3$, and decays for $-1<w<-1/3$.
The growing-mode solution~\cite{Musco:2018rwt} for the fluid velocity $U$, combined with Eq.~\eqref{eq:initial_densities_geometry}, gives
\begin{equation}
\mathcal E(t,\tilde r) \equiv\frac{U}{HR} - 1 
=-\frac{\epsilon^2\Cc(\tilde r)}{3(1+w)x^2}+O(\epsilon^4),
\label{eq:growing_E}
\end{equation}
where a negative $\mathcal E$ measures the fractional slowing of the fluid relative to the background expansion. At leading order $\delta/\epsilon^2$, $\delta_M/\epsilon^2$ and $\mathcal E/\epsilon^2$ are functions of $x$ only: this is the sense in which the super-horizon growing mode is self-similar, with the curvature profile still freely specified, its physical scale growing as $a(t)$ while its rescaled shape remains unchanged. 

The common time-dependent factor and the $w$-dependent prefactor cancel out from the normalized spatial derivatives. Since $\mathcal E\propto\Cc/\tilde r^2$, we have 
\[
\frac{\tilde r \partial_{\tilde r}\mathcal E}{\mathcal E} = \frac{\tilde r\partial_{\tilde r}\Cc}{\Cc} - 2 ,
\] 
and at the ordinary compaction maximum
\begin{align}
\left.\frac{\tilde r\partial_{\tilde r}\delta}{\delta}\right|_{\tilde r_m}&=-(2+4\alpha),\nonumber\\
\left.\frac{\tilde r\partial_{\tilde r}\mathcal E}{\mathcal E}\right|_{\tilde r_m}&=-2,
\label{eq:growing_gradients}\\
\left.\frac{\tilde r^2\partial_{\tilde r}^2\mathcal E}{\mathcal E}\right|_{\tilde r_m}&=6-4\alpha. \nonumber
\end{align}
The logarithmic slope of $\mathcal E$ at $\tilde r_m$ is always $-2$, because the compaction derivative vanishes there. Profiles with different $\alpha$ differ in the second derivative of $\mathcal E$ and in the density gradient relative to its local value: $\alpha$ links the local compaction curvature to how both the density and the fractional slowing vary near the peak.

At the averaged maximum, differentiating Eq.~\eqref{eq:initial_densities_geometry} gives instead
\begin{equation}
\left.\frac{\tilde r\partial_{\tilde r}\delta}{\delta_M}\right|_{\tilde r_{\rm av}}
=\frac13\left[\frac{\tilde r_{\rm av}^2\partial_{\tilde r}^2\Cc(\tilde r_{\rm av})}{\Cc(\tilde r_{\rm av})}-2\right].
\label{eq:averaged_peak_density_gradient}
\end{equation}
We normalize by $\delta_M$ so that the expression remains regular even at $\aav=3/4$, where the local density contrast vanishes.
The slope of $\Cc$ there is fixed by $\aav$ through Eq.~\eqref{eq:alphaav_slope}, while the density gradient also requires its curvature at the same radius, described by the third derivative of $\Cb$.

The other two parameters probe different parts of the same fluid profile. Substituting $\Cc\propto\tilde r^2\mathcal E$ into the interior mean, and evaluating the logarithmic slope at $\tilde r_{\rm av}$, gives respectively
\begin{equation}
3+\eta=\frac{\tilde r_m^5\mathcal E(t,\tilde r_m)}
{\displaystyle\int_0^{\tilde r_m}\mathcal E(t,s)s^4\dd s},\quad
\left.\frac{\tilde r\partial_{\tilde r}\mathcal E}{\mathcal E}\right|_{\tilde r_{\rm av}}
=-2-\frac43\aav.
\label{eq:growing_eta_av}
\end{equation}
The first relation expresses $\eta$ as the contrast between the velocity perturbation at the ordinary peak and its weighted interior integral; the weight $s^4$ combines the spherical measure $s^2\dd s$ with the extra $s^2$ relating  $\mathcal E$ to $\mathcal{C}$ in \eqref{eq:growing_E}. It carries cumulative information that the local curvature $\alpha$ does not fix. The second relation shows that $\aav$ fixes the logarithmic slope of $\mathcal E$ at the averaged maximum, sampling the outer behaviour beyond $\tilde r_m$.

\subsection{Acoustic response}\label{sec:acousticinterpretation}
\noindent
We now specialize to radiation, $w=c_s^2=1/3$, for which the growing sound cone samples the primordial potential with the uniform kernel of Eq.~\eqref{eq:W}. Reducing the amplitude at fixed shape of $\Kr$, we construct a linear acoustic reference with the same $\alpha$, $\eta$ and $\aav$. To relate them to the linear acoustic response, we use $r$ and $\tilde{r}$ interchangeably at first order, since their coordinate difference affects the linear compaction only at second order. Writing this compaction as $\Cc_{\rm lin}(r)$, with maximum at $r_m$, and integrating $\Cc_{\rm lin}=-\tfrac43 r\partial_r\zeta_{p,\rm lin}$ with $\zeta_{p,\rm lin}(\infty)=0$ yields
\begin{equation}
\zeta_{p,\rm lin}(r)=\frac34\int_r^\infty\frac{\Cc_{\rm lin}(u)}u\dd u.
\label{eq:zeta_weakK_work}
\end{equation}
The central fluid-velocity response then follows from Eq.~\eqref{eq:centralrate},
\begin{equation}
\begin{aligned}
\lim_{r\to0}\frac U{HR}-1
&=\frac34\left[\Cc_{\rm lin}(q)-q\partial_{q}\Cc_{\rm lin}(q)\right]_{q=\ell}\\
&\quad+O\!\left(\Cc_{\rm lin}(r_m)^2\right).
\end{aligned}
\label{eq:acousticK_work}
\end{equation}
To compare profiles independently of their amplitude, define the radial function
\begin{equation}
\mathcal V(r)=\frac34\,
\frac{\Cc_{\rm lin}(r)-r\partial_r\Cc_{\rm lin}(r)}{\Cc_{\rm lin}(r_m)},
\label{eq:radial_response_work}
\end{equation}
computed from the initial spatial profile, while the time dependence of the central velocity in Eq.~\eqref{eq:acousticK_work} is obtained by evaluating it at the growing sound-horizon radius $r=\ell(\tau)=c_s\tau$. In other words, $\mathcal V(\ell(\tau))$ is the linear central response per unit peak compaction as the sound horizon sweeps through successive initial radii.

Using $\partial_r\Cc_{\rm lin}(r_m)=0$, the definitions~\eqref{eq:alpha_work} and~\eqref{eq:eta_work} in the weak-amplitude limit, and integrating Eq.~\eqref{eq:radial_response_work} by parts, we obtain
\begin{align}
\mathcal V(r_m)&=\frac34,\qquad r_m\mathcal V_{,r}(r_m)=3\alpha,\nonumber\\
\frac1{r_m^3}\int_0^{r_m}\mathcal V(r)r^2\dd r&=\frac3{3+\eta}-\frac34,
\label{eq:acoustic_eta_work}
\end{align}
where $\mathcal V_{,r}=\dd\mathcal V/\dd r$. This shows that $\alpha$ fixes the slope of the response function at $r_m$, while $\eta$ fixes its weighted integral inside $r_m$: they describe the central acoustic response as the sound horizon samples the initial interior up to the compaction peak.

At $\eta=1$, $\Cb_{\rm lin}(r_m)/\Cc_{\rm lin}(r_m)=3/4$ and the weighted integral vanishes. 
With $r=c_s\tau$, this expresses a cancellation, weighted by $\tau^2\dd\tau$,
between periods when the central expansion is slower or faster
than the background. At $\tau_m=r_m/c_s$, however, $\mathcal V(r_m)=3/4$ and the instantaneous response is positive.

The interpretation of $\aav$ uses the same response up to $\tau_{\rm av}=r_{\rm av}/c_s$. Let $\mathcal E_0(\tau)$ be the linear part of the central response~\eqref{eq:acousticK_work}, and define its weighted time average
\begin{equation}
\langle\mathcal E_0\rangle_{\rm av}
=\frac3{\tau_{\rm av}^3}\int_0^{\tau_{\rm av}}\mathcal E_0(\tau)\tau^2\dd\tau.
\label{eq:acoustic_time_average}
\end{equation}
Integrating Eq.~\eqref{eq:acousticK_work} by parts and using the equality
$\Cb_{\rm lin}(r_{\rm av})=\Cc_{\rm lin}(r_{\rm av})$,
which follows from Eq.~\eqref{eq:compaction_mean_radial}
at the maximum of the mean compaction, gives
\begin{align}
\langle\mathcal E_0\rangle_{\rm av}&=\frac34\Cc_{\rm lin}(r_{\rm av}),\nonumber\\
\mathcal E_0(\tau_{\rm av})&=\left(\frac34+\aav\right)\Cc_{\rm lin}(r_{\rm av}),
\end{align}
and hence
\begin{equation}
\boxed{\aav=\frac34\left[\frac{\mathcal E_0(\tau_{\rm av})}{\langle\mathcal E_0\rangle_{\rm av}}-1\right].}
\label{eq:alphaav_acoustic}
\end{equation}
The parameter $\aav$ therefore compares the instantaneous response with its weighted time average at the moment the sound horizon reaches the averaged maximum, with a weight inherited from the spherical spatial average. 
The acoustic dictionary is then complete: $\alpha$ describes the local change of the response at the ordinary peak, $\eta$ its accumulated interior contribution, and $\aav$ the instantaneous-to-cumulative contrast at the averaged maximum. Section~\ref{sec:families} will assess how these geometrical properties organize the measured primordial black hole thresholds and their residual dependence on profile family.

Before ending this section, a final caveat is necessary.
The acoustic interpretation above uses a weak-amplitude reference
constructed at fixed shape of $\Kr$. For a profile specified
instead using $\zeta_p(r)$, we can reconstruct its corresponding
$\Kr$ profile at a given amplitude. However, the non-linear relation 
between $\Kr$ and $\zeta_p(r)$ implies that reducing the amplitude 
at fixed shape of $\zeta_p(r)$ generally changes the shape parameters. 
In addition, near the primordial black hole threshold, the non-linear evolution can also 
change both the profile shape and the acoustic propagation through the 
evolving fluid and geometry. Whether a corresponding acoustic relation
survives in that regime requires a non-linear dynamical analysis,
which we leave for future work.

\section{Numerical results}\label{sec:families}
\noindent
Using the archived threshold sequences of~\cite{Musco:2018rwt,Young:2019nonlinear},
we compute the shape parameters and critical compaction averages for profile families specified through $\Kr$ or $\zeta_p(r)$, comparing their PBH thresholds in a radiation dominated fluid, $w=1/3$.

\subsection{Critical initial profiles}\label{sec:profiles}\label{subsec:profile_families}
\noindent

\begin{figure*}[p]
\centering
\includegraphics[width=\textwidth]{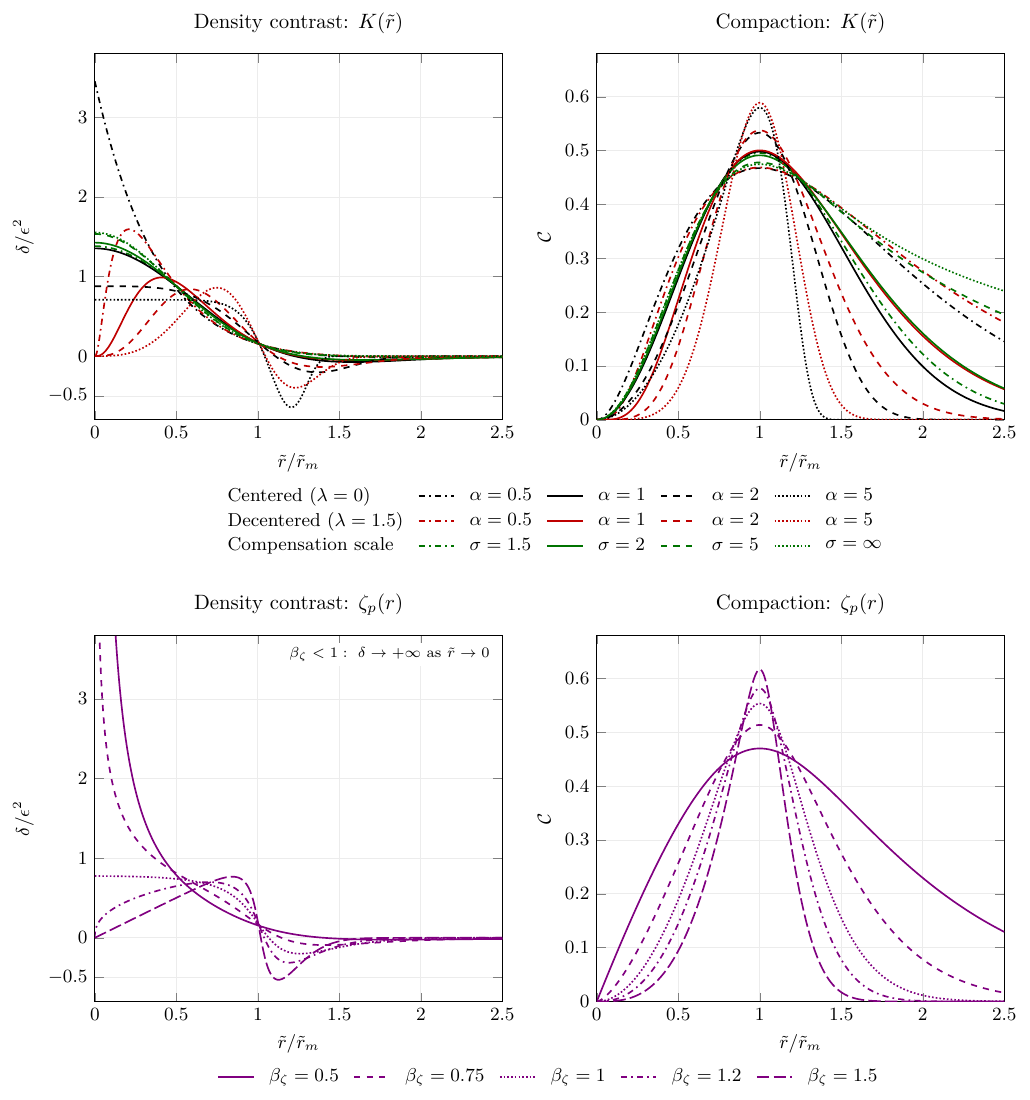}
\caption{
Critical initial profiles for a radiation fluid, $w=1/3$,
specified through $\Kr$ (top) and $\zeta_p(r)$ (bottom):
density contrast (left) and compaction (right).
Each curve uses its measured threshold amplitude.
The upper panels show the exponential profiles of
Eq.~\eqref{eq:family_work} with $\lambda=0$ (black, centered)
or $\lambda=1.5$ (red, decentered), each at $\alpha=0.5,1,2,5$.
Green curves show profiles of Eq.~\eqref{eq:sigma_profile_work}
with compensation scales $\sigma=1.5,2,5$ and the limit
$\sigma\to\infty$, corresponding to
$\alpha\simeq0.949,0.870,0.677,0.642$, respectively.
The finite-$\sigma$ profiles are globally compensated, whereas
the limit gives an uncompensated Gaussian density profile.
The shape in the limit $\sigma\to1$, not plotted, coincides
with that  of the centered exponential profile at $\alpha=1$.
The lower panels show Eq.~\eqref{eq:zeta_family_work} at
$\beta_\zeta=0.5,0.75,1,1.2,1.5$, corresponding to
$\alpha\simeq0.596,1.59,3.43,5.93,12.9$, respectively.
All panels use $\tilde r/\tilde r_m$; for the $\zeta_p(r)$
profiles, $\tilde r=r e^{\zeta_p(r)}$.
The left panels show the time-independent growing-mode
coefficient $\delta/\epsilon^2$, with
$\epsilon(t)=(aH\tilde r_m)^{-1}$, retaining the relative
critical amplitudes. At $\tilde r=\tilde r_m$, the compaction
equals $\delta_c$ and $\delta/\epsilon^2=\delta_c/3$,
as required by Eq.~\eqref{eq:ordinary_density_ratio}.
For $\beta_\zeta<1$, the analytic density has an integrable
central cusp extending above the plotted range, while
the compaction tends to zero at the centre.
} 
\label{fig:initial_profiles_K_zeta}
\end{figure*}

\noindent
For profiles specified in $\Kr$~\cite{Musco:2018rwt}, Eq.~\eqref{eq:initialC_work} gives the compaction $\Cc\propto K\tilde r^2$, so we present these families directly through their compaction profiles, each normalized by its peak value. Consider first the exponential family
\begin{equation}
\!\!\!\!
\frac{\Cc(\tilde{r})}{\Cc(\tilde{r}_m)}=
\left(\frac{\tilde{r}}{\tilde{r}_m}\right)^{2\lambda+2}
\exp\!\left[\frac{\lambda+1}{\beta}
\left(1-\left(\frac{\tilde{r}}{\tilde{r}_m}\right)^{2\beta}\right)\right]
\label{eq:family_work}
\end{equation}
where $\beta>0$ controls the exponential falloff and $\lambda\ge0$ is the decentering parameter: for $\lambda=0$ the density is centrally peaked; for $\lambda>0$ it vanishes at the centre and has an off-centre maximum.

The shape parameters follow analytically from the normalized radial derivatives
\begin{align*}
\frac{\partial_{\tilde{r}}\Cc(\tilde{r})}{\Cc(\tilde{r})}
&=\frac{2(\lambda+1)}{\tilde{r}}
\left[1-\left(\frac{\tilde{r}}{\tilde{r}_m}\right)^{2\beta}\right], \\
\frac{\tilde r^2\partial_{\tilde r}^2\Cc}{\Cc}
&=\left(\frac{\tilde r\partial_{\tilde r}\Cc}{\Cc}\right)^2
+(2\beta-1)\frac{\tilde r\partial_{\tilde r}\Cc}{\Cc}
-4\beta(\lambda+1).
\end{align*}
Using Eq.~\eqref{eq:alpha_work} gives
\begin{equation}
\alpha=\beta(\lambda+1),
\label{eq:family_alpha_work}
\end{equation}
with $\beta=\alpha$ only for centered profiles ($\lambda=0)$.
The interior average also gives $\eta$ in closed form. Setting
\begin{equation}
z=\frac{\lambda+1}{\beta},\qquad
\nu=\frac{2\lambda+5}{2\beta},
\label{eq:family_gamma_args_work}
\end{equation}
and substituting Eq.~\eqref{eq:family_work} into Eq.~\eqref{eq:initialmean_work}, we find
\begin{align}
\frac{\Cb(\tilde{r}_m)}{\Cc(\tilde{r}_m)}
&=\frac{3e^z}{2\beta}\,z^{-\nu}\gamma(\nu,z),\nonumber\\
\eta&=\frac{2\beta e^{-z}z^\nu}{\gamma(\nu,z)}-3,
\label{eq:family_eta_work}
\end{align}
where $\gamma(\nu,z)=\int_0^z t^{\nu-1}e^{-t}\dd t$. At fixed $\lambda$, varying $\beta$ traces a particular relation between $\eta$ and $\alpha$; varying $\lambda$ changes this relation together with the interior mean at the same peak curvature.

For the exponential family, $\tilde r_{\rm av}$ is found from $\Cb=\Cc$, and Eq.~\eqref{eq:alphaav_slope} gives
\begin{equation}
\aav=\frac32(\lambda+1)
\left[\left(\frac{\tilde r_{\rm av}}{\tilde r_m}\right)^{2\beta}-1\right].
\label{eq:alphaav_exponential}
\end{equation}
Fixing $\lambda$ and $\beta$ thus fixes $\eta$, $\aav$ and the ratio of the two peak radii.

Being centered therefore does not select a unique $\eta$. For $\lambda=0$, $\eta\to0$ as $\alpha\to0$ within this particular family, but this is not a general equivalence between $\alpha=0$ and $\eta=0$. For the centered exponential family, $0<\eta<2$, with $\eta\to2$ as $\alpha\to\infty$. 

Centered profiles with a variable compensation scale are specified by the initial density contrast
\begin{equation}
\delta(\tilde{r})\propto e^{-\tilde{r}^2/(2d^2)}
-\sigma^{-3}e^{-\tilde{r}^2/(2\sigma^2d^2)},
\label{eq:sigma_profile_work}
\end{equation}
where $d$ sets the radial scale and $\sigma>1$ sets the relative width of the compensating term. For every finite $\sigma$, the profile is globally compensated, with the compensating region becoming broader and shallower as $\sigma$ increases.
The normalized compaction follows by integrating the density contrast. With $x=\tilde r/d$, define
\begin{align}
F(x)&=\sqrt{\frac\pi2}\operatorname{erf}\!\left(\frac{x}{\sqrt2}\right)-x e^{-x^2/2},\nonumber\\
D_\sigma(x)&=F(x)-F(x/\sigma).
\end{align}
Then
\begin{equation}
\frac{\Cc(\tilde r)}{\Cc(\tilde r_m)}
=\frac{x_m}{x}\frac{D_\sigma(x)}{D_\sigma(x_m)},
\label{eq:sigma_curvature}
\end{equation}
where $x_m=\tilde r_m/d$ locates the compaction maximum. Once $x_{\rm av}=\tilde r_{\rm av}/d$ is found from $\Cb=\Cc$, Eq.~\eqref{eq:alphaav_slope} gives
\begin{equation}
\aav=\frac34\left[1-\frac{x\partial_xD_\sigma(x)}{D_\sigma(x)}\right]_{x=x_{\rm av}}.
\label{eq:alphaav_sigma}
\end{equation}
For this family the energy density remains centrally peaked. After amplitude normalization, the limit \mbox{$\sigma\to1$} gives the Mexican-hat density shape \mbox{$\delta\propto(1-x^2/3)e^{-x^2/2}$}, equivalent to the centered exponential family with $\lambda=0$ and $\alpha=1$. At fixed radius, the limit $\sigma\to\infty$ gives an uncompensated Gaussian density profile. 

The upper panels of Fig.~\ref{fig:initial_profiles_K_zeta} illustrate
these $\Kr$ families on a common normalized radius. Increasing $\alpha$ sharpens the compaction peak, whereas varying $\lambda$ at fixed $\alpha$ redistributes the density within it. Changing $\sigma$ mainly alters the compensating region and the outer falloff, with a smaller change of the peak curvature.

\par\addvspace{\baselineskip}
\noindent
The family assigned directly in $\zeta_p$~\cite{Young:2019nonlinear} generalizes the Gaussian curvature profile of Sec.~\ref{sec:gaussian} by varying its exponent:
\begin{equation}
\zeta_p(r)=\mathcal A\exp\!\left[-\left(\frac r{r_m}\right)^{2\beta_\zeta}\right],
\label{eq:zeta_family_work}
\end{equation}
where $\beta_\zeta>0$ and $r_m$ is the compaction-peak radius in the isotropic coordinate, with $\tilde{r}_m=r_m e^{\mathcal A/e}$. The choice $\beta_\zeta=1$ recovers the Gaussian with $r_m=\sqrt2\sigmag$. Here the map from $\zeta_p$ to the compaction includes a quadratic term in $\Phi=-r\partial_r\zeta_p$. Expressing the compaction in $r$ through Eq.~\eqref{eq:initialmap_work}, we get
\begin{align}
\Phi_m&=\frac{2\beta_\zeta\mathcal A}{e},\qquad
\Cc(r)=\frac{3(1+w)}{5+3w}\Phi(r)[2-\Phi(r)],\nonumber\\
\alpha&=\frac{2\beta_\zeta^2}{(1-\Phi_m)(2-\Phi_m)}.
\label{eq:zeta_alpha_family_work}
\end{align}
The geometrical $\alpha$ therefore depends on both the exponent and the amplitude. At each measured threshold, 
\[ \Phi_m=1-\sqrt{1-\frac{(5+3w)\delta_c}{3(1+w)}}
\]
fixes $\mathcal A_c$ on the Type-I branch. The interior mean is evaluated using $\dd\tilde{r}=e^{\zeta_p}(1-\Phi)\dd r$,
\begin{align}
\Cb(\tilde r_m)&=
\frac{9(1+w)}{(5+3w)\tilde r_m^3}
\int_0^{r_m}
\Phi(2-\Phi)(1-\Phi)\,r^2e^{3\zeta_p}\dd r,
\nonumber\\
\eta&=
\frac{9(1+w)\Phi_m(2-\Phi_m)}
{(5+3w)\Cb(\tilde r_m)}-3,
\label{eq:zeta_eta_family_work}
\end{align}
and the integral is evaluated numerically at the threshold amplitude
measured for each profile. Substituting this expression for
$\Cb(\tilde r_m)$ into $\eta$ cancels the common $w$-dependent
prefactor, making $\eta$ independent of the equation of state
at fixed $\zeta_p(r)$. At the critical amplitudes considered, the density is centrally peaked for $\beta_\zeta\le1$ and off-centre for $\beta_\zeta>1$. For $\beta_\zeta<1$, the density has an integrable central cusp, $\delta\propto r^{2\beta_\zeta-2}$: the spherical mass integral remains
finite, with $\Delta M\propto r^{2\beta_\zeta+1}$ and hence
$\Cc\propto r^{2\beta_\zeta} \to 0$ at the centre.
The lower panels of Fig.~\ref{fig:initial_profiles_K_zeta} illustrate
this behaviour, with the cusped density curves extending above
the displayed range. At the averaged maximum, located by $\Cb=\Cc$,
Eq.~\eqref{eq:alphaav_slope} takes the following form
in the isotropic coordinate:
\begin{equation}
\aav=-\left.\frac{3r\partial_r\Phi}{4\Phi(1-\Phi/2)}\right|_{r=r_{\rm av}},
\label{eq:alphaav_Phi}
\end{equation}
with $\tilde r_{\rm av}=r_{\rm av}e^{\zeta_p(r_{\rm av})}$, and for Eq.~\eqref{eq:zeta_family_work}
\begin{equation}
\aav=\frac{3\beta_\zeta}{2}
\frac{(r_{\rm av}/r_m)^{2\beta_\zeta}-1}{1-\Phi(r_{\rm av})/2}.
\label{eq:alphaav_zeta}
\end{equation}
For a fixed functional form in $\zeta_p$ these quantities generally depend on the amplitude, because both the compaction and the coordinate transformation are non-linear.

The correlation between $\alpha$ and $\aav$ depends on the specific family of curvature profiles. In the exponential $\Kr$ family the same exponent controls both curvatures, Eqs.~\eqref{eq:family_alpha_work} and~\eqref{eq:alphaav_exponential}, and the relation is approximately proportional. For the family assigned in $\zeta_p$, the factor $(1-\Phi_m)^{-1}$ in Eq.~\eqref{eq:zeta_alpha_family_work} can strongly enhance $\alpha$ as the Type-I boundary is approached, while Eq.~\eqref{eq:alphaav_zeta}, evaluated at the outer radius, has no such factor. 

Table~\ref{tab:critical_profiles_fig3}
collects the parameters of Fig.~\ref{fig:initial_profiles_K_zeta}, summarizing the values of $\alpha$, $\eta$ and $\aav$, the threshold $\delta_c$ and the critical values $\Cb_c(\tilde r_m)$ and $\Cb_c(\tilde r_{\rm av})$.

\begin{figure*}[t]
\centering\includegraphics[scale=1]{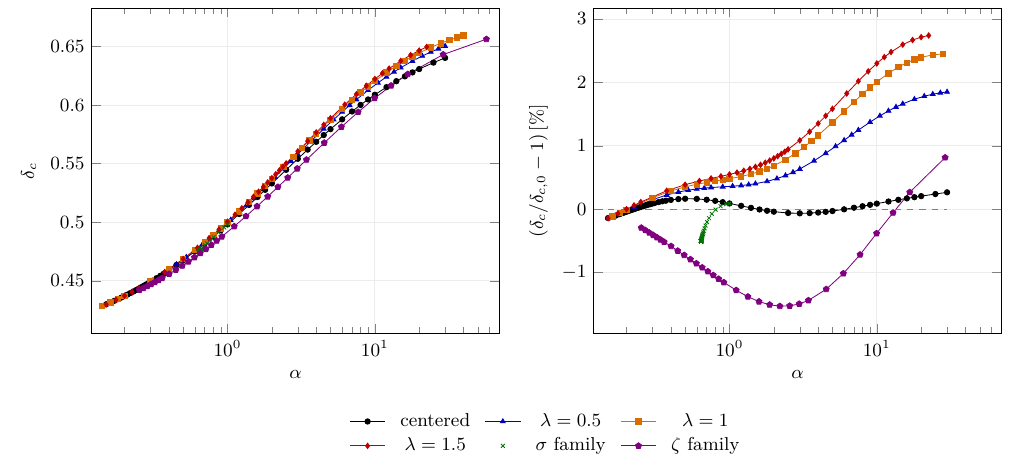}
\caption{Critical peak compaction (left) and percentage difference from the smooth fit to the centered exponential sequence at the same $\alpha$ (right). All 284 tabulated entries appear on the left, over the full tabulated range of each family; the right panel is restricted to the calibration interval of the centered reference. Symbols mark tabulated thresholds; lines connect points within each exponential family and the $\zeta$ sequence. Green crosses show the centered $\sigma$ sequence, purple pentagons the family assigned in $\zeta$.}
\label{fig:threshold_work}
\end{figure*}

\begin{table}[b!]
\caption{Measured peak thresholds, shape parameters and critical
compaction averages for the initial profiles shown in
Fig.~\ref{fig:initial_profiles_K_zeta}, for radiation ($w=1/3$).
The parameters and averages are computed from the same critical
profiles. Derived quantities and thresholds are rounded to
three significant figures.}
\label{tab:critical_profiles_fig3}
\begin{ruledtabular}
\begin{tabular}{lrrrrrr}
Profile & $\alpha$ & $\eta$ & $\aav$ & $\delta_c$
& $\Cb_c(\tilde r_m)$ & $\Cb_c(\tilde r_{\rm av})$\\
\hline
$\lambda=0$ & 0.5 & 0.427 & 0.450 & 0.468 & 0.409 & 0.434\\
$\lambda=0$ & 1 & 0.669 & 0.863 & 0.498 & 0.407 & 0.441\\
$\lambda=0$ & 2 & 0.966 & 1.66 & 0.533 & 0.403 & 0.445\\
$\lambda=0$ & 5 & 1.37 & 3.99 & 0.579 & 0.398 & 0.441\\
\hline
$\lambda=1.5$ & 0.5 & 0.474 & 0.441 & 0.469 & 0.405 & 0.432\\
$\lambda=1.5$ & 1 & 0.787 & 0.828 & 0.500 & 0.396 & 0.438\\
$\lambda=1.5$ & 2 & 1.23 & 1.54 & 0.538 & 0.381 & 0.437\\
$\lambda=1.5$ & 5 & 2.04 & 3.50 & 0.589 & 0.351 & 0.418\\
\hline
$\sigma=1.5$ & 0.949 & 0.654 & 0.814 & 0.496 & 0.407 & 0.441\\
$\sigma=2$ & 0.870 & 0.630 & 0.736 & 0.491 & 0.406 & 0.439\\
$\sigma=5$ & 0.677 & 0.569 & 0.528 & 0.478 & 0.402 & 0.434\\
$\sigma\to\infty$ & 0.642 & 0.558 & 0.485 & 0.475 & 0.400 & 0.432\\
\hline
$\beta_\zeta=0.5$ & 0.596 & 0.402 & 0.499 & 0.470 & 0.414 & 0.436\\
$\beta_\zeta=0.75$ & 1.59 & 0.768 & 1.13 & 0.514 & 0.409 & 0.444\\
$\beta_\zeta=1$ & 3.43 & 1.20 & 2.02 & 0.553 & 0.395 & 0.441\\
$\beta_\zeta=1.2$ & 5.93 & 1.58 & 2.90 & 0.581 & 0.380 & 0.432\\
$\beta_\zeta=1.5$ & 12.9 & 2.23 & 4.46 & 0.617 & 0.354 & 0.410\\
\end{tabular}
\end{ruledtabular}
\end{table}

\subsection{Primordial black hole formation thresholds}\label{subsec:numerical_results}

We compare the same critical initial profiles through three amplitude measures: the peak compaction $\delta_c$, and its interior mean evaluated at $\tilde r_m$ and $\tilde r_{\rm av}$. This distinguishes the variation of the critical peak amplitude from the effect of the averaging radius.

A one-parameter sequence within the families of Sec.~\ref{sec:profiles} selects a relation $\eta(\alpha)$; more general profiles allow the peak curvature and the interior mean to vary independently, within the profile constraints. At threshold, $\delta_c\equiv\Cc_c(\tilde{r}_m)$, Eq.~\eqref{eq:eta_work} gives the geometrical peak-to-mean conversion
\begin{equation}
\boxed{\Cb_c(\tilde{r}_m)=\frac{3\delta_c}{3+\eta}}
\label{eq:criticalmean_work}
\end{equation}

\begin{figure*}[t]
\centering\includegraphics[scale=1]{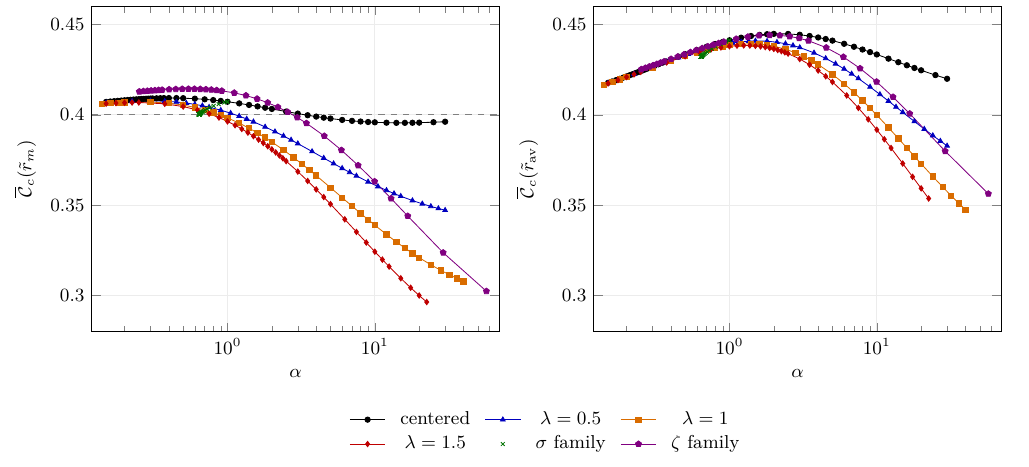}
\caption{Actual critical interior mean at the ordinary compaction peak $\tilde r_m$ (left) and at its own maximum $\tilde r_{\rm av}$ (right), as a function of $\alpha$ for all 284 cases of Fig.~\ref{fig:threshold_work}. In the left panel, the centered exponential and $\sigma$ sequences remain close to $0.4$ (dashed line), while decentered profiles reach substantially smaller means. The $\zeta$ sequence also departs from $0.4$ as its density becomes off-centre. The panels use the same scales.}
\label{fig:mean_work}
\end{figure*}
\noindent
showing that a constant critical mean requires $\delta_c$ to vary
in proportion to $3+\eta$ along the profile family.
The critical means are reconstructed from the measured peak
thresholds and the geometry of the initial profiles, without
imposing a common value. 

Figures~\ref{fig:threshold_work} and~\ref{fig:mean_work} extend
the comparison to all 284 tabulated profiles. The left panel of Fig.~\ref{fig:threshold_work} shows a nearly
common dependence of the peak threshold $\delta_c$ on $\alpha$, while
the right panel resolves residual differences of a few per cent relative to the centered reference~\eqref{eq:smooth_alpha_fit}. 

Figure~\ref{fig:mean_work} shows how this behavior changes
when the critical amplitude is expressed through the averaged compaction.
At the ordinary peak (left), the simple centered profile families remain
close to $0.4$, whereas decentered profiles can have substantially
smaller critical means. Through Eq.~\eqref{eq:criticalmean_work},
this difference reflects the variation of $\eta$ at nearly
unchanged value of $\delta_c$.

At the averaged maximum (right), the sequences lie close
to a common increasing branch for $\alpha\lesssim1$ and separate
progressively at larger $\alpha$. The larger averaging radius
reduces the separation between the centered and decentered
exponential sequences, but does not remove their profile dependence.

By Eq.~\eqref{eq:criticalmean_work}, a critical interior mean close to $0.4$ requires
\begin{equation}
\Cb_c(\tilde r_m)\simeq0.4
\quad\Longleftrightarrow\quad
\eta(\alpha)\simeq\frac{3\delta_c(\alpha)}{0.4}-3.
\label{eq:eta_required_work}
\end{equation}
This particular relation is approximately followed by the simple centered profiles studied here. Changing the functional form of the curvature profiles can alter $\eta(\alpha)$ substantially while leaving $\delta_c(\alpha)$ nearly unchanged, thereby changing the critical interior mean $\Cb_c(\tilde r_m)$. For the centered exponential $\Kr$ profiles ($\lambda=0$),
the compact fit~\eqref{eq:smooth_alpha_fit}
predicts $\Cb_c(\tilde r_m)=0.4$ at $\alpha\simeq3.54$.

The limiting geometry makes the point clear: at fixed $\lambda$, Eq.~\eqref{eq:family_eta_work} gives $\eta\to2\lambda+2$ as $\beta\to\infty$. If the peak threshold tends to $2/3$, Eq.~\eqref{eq:criticalmean_work} gives
\begin{equation}
\Cb_c(\tilde{r}_m)\longrightarrow\frac2{2\lambda+5},
\label{eq:mean_limit_work}
\end{equation}
which recovers $0.4$ only in the centered limit $\lambda=0$. As $\beta\to\infty$ at fixed $\lambda$, the interior profile becomes $\Cc(\tilde r)/\Cc(\tilde r_m)\to(\tilde r/\tilde r_m)^{2\lambda+2}$; therefore increasing $\lambda$ concentrates the compaction near its peak and lowers its interior mean.

\noindent
For the centered exponential profile family, imposing
$\Cb_c(\tilde r_m)=0.4$ gives the analytic estimate in terms of gamma functions given in~\cite{Escriva:2019phb},
\begin{equation}
\delta_{c,\gamma}(\alpha)=\frac4{15}
\frac{e^{-1/\alpha}\alpha^{1-\frac5{2\alpha}}}
{\gamma(\frac5{2\alpha},1/\alpha)},
\label{eq:gamma_threshold}
\end{equation}
where Eq.~\eqref{eq:family_eta_work} has been evaluated at
$\lambda=0$, $\beta=\alpha$.
Residual differences of a few per cent between profiles
at fixed $\alpha$ were already found in
\cite{Musco:2018rwt}, with further tests on Type-I
families reported in~\cite{Germani:2025core}.

\begin{figure*}[t]
\centering
\includegraphics[scale=1]{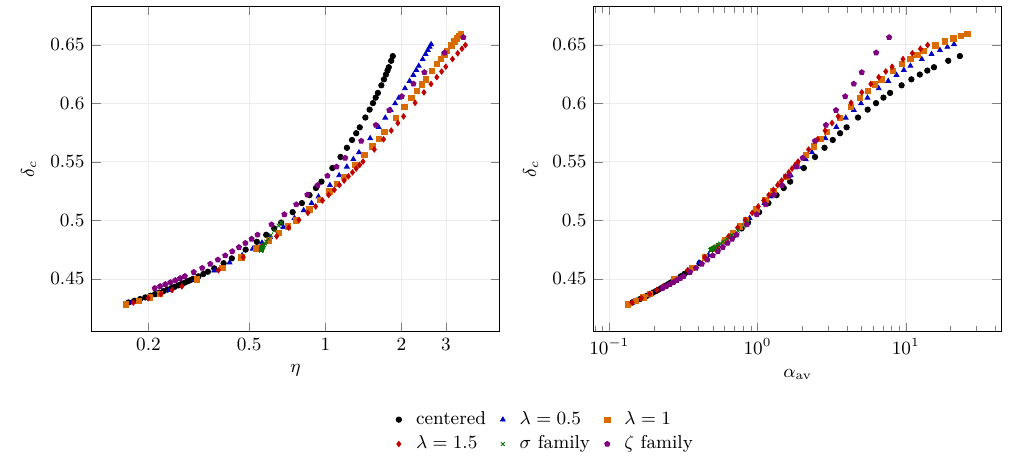}
\caption{Peak threshold as a function of the interior contrast
$\eta$ (left) and the averaged-peak curvature $\aav$ (right),
for the same 284 tabulated cases and families as in
Figs.~\ref{fig:threshold_work} and~\ref{fig:mean_work}.
All points are shown, with no fitted curves.
The comparison in $\alpha$ is shown in the left panel of
Fig.~\ref{fig:threshold_work}.
Both horizontal axes are logarithmic; the panels share the same
vertical scale and symbols as that comparison.
For the $\zeta$ family the shape parameters are evaluated at
the measured critical amplitude.}
\label{fig:alpha_eta_comparison}
\end{figure*}
\noindent
The super-horizon fit of
\cite{Musco:2020jjb} can be improved with a continuous global approximation
calibrated on the 51 centered exponential profiles over
$0.15\le\alpha\le30$,
\begin{equation}
\boxed{\delta_{c,\mathrm{fit}}(\alpha)=\frac25+\frac4{15}\,
\frac{(\alpha/2)^{0.791}}{1+(\alpha/2)^{0.791}}.}
\label{eq:smooth_alpha_fit}
\end{equation}
With the scale fixed at $2$, the exponent is fitted by minimizing
relative squared residuals with quadrature weights in $\ln\alpha$,
leaving $\alpha$ as the only profile parameter.
Table~\ref{tab:calibration_validation} compares its accuracy with
the earlier fit and the gamma-function estimate on the same
profiles. The maximum relative error is below $0.3\%$ within
the calibration interval. The compact fit follows the numerical
centered sequence more closely, including its departures from
the constant-mean condition built into
Eq.~\eqref{eq:gamma_threshold}.

The limits $2/5$ and $2/3$ fix the correction amplitude $4/15$,
with the monotonic rise consistent with stronger pressure gradients
and faster variation of the linear acoustic response as $\alpha$ increases.
The fit remains within a few per cent of Eq.~\eqref{eq:gamma_threshold}
outside the calibration interval, agreeing at both limits.

Figure~\ref{fig:alpha_eta_comparison} plots the value of $\delta_c$
directly against $\eta$ and $\aav$, to be compared with its
dependence on $\alpha$ in the left panel of
Fig.~\ref{fig:threshold_work}.
The larger separation between profile families at fixed $\eta$ shows
that the parameters are not equivalent one-parameter descriptions:
$\alpha$ captures the peak threshold more closely, while $\eta$
characterizes the interior mean relative to the peak.
The spread at fixed $\aav$ also depends on the profile family, motivating
a combined calibration of these complementary geometrical
properties.

\subsection{Primordial black hole threshold calibration}\label{sec:calibration}
\noindent
We calibrate the residual dependence using $\Kr$ profiles
with different interior shapes and compensation scales,
giving each family equal weight. The polynomial and core--tail
profiles are defined in Appendix~\ref{app:initialdiagnostics}.
To test whether the correction also works for other families,
we leave out one family at a time, refitting only the two
correction coefficients to the others while keeping the
centered reference fit fixed, and comparing the predictions
with the numerical thresholds of the excluded family.

For the residual calibration we set
$\delta_{c,0}(\alpha)=\delta_{c,\mathrm{fit}}(\alpha)$.
The associated geometrical reference is the centered exponential
profile~\eqref{eq:family_work}, with $\lambda=0$ and $\beta=\alpha$;
its interior parameter $\eta_0(\alpha)$ follows from
Eq.~\eqref{eq:family_eta_work}, and its averaged-peak curvature is
\begin{equation}
\begin{aligned}
\alpha_{{\rm av},0}(\alpha)&=\frac32\left[
\left(\frac{\tilde r_{{\rm av},0}}{\tilde r_m}\right)^{2\alpha}
-1\right],\\
\Cb_0(\tilde r_{{\rm av},0})&=\Cc_0(\tilde r_{{\rm av},0}),
\end{aligned}
\label{eq:reference_geometry}
\end{equation}
where the second relation is solved numerically using the
average~\eqref{eq:initialmean_work}.
Both geometrical parameters are independent of the reference
amplitude, and no tabulated interpolation is needed.

\begin{figure*}[t]
\centering
\includegraphics[scale=1]{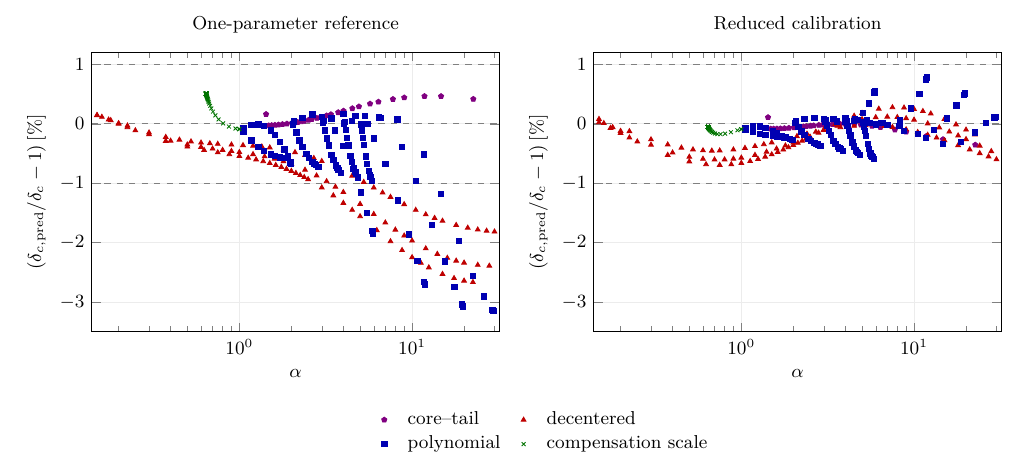}
\caption{Residuals of the smooth one-parameter
reference~\eqref{eq:smooth_alpha_fit} (left) and of the reduced
three-parameter calibration (right).
All 329 non-reference $K$ cases are shown, with predictions
obtained by excluding their complete profile family group
from the calibration.
The one-parameter reference is the same in both panels, and its
geometrical parameters are computed directly from the centered
exponential profile.
Dashed guides mark zero and $\pm1\%$; the axes have the same scales.}
\label{fig:calibration_residuals}
\end{figure*}

Define the logarithmic contrasts
\begin{equation}
\begin{aligned}
\Delta_{\rm av}&=\ln
\frac{3/4+\alpha_{{\rm av},0}(\alpha)}{3/4+\aav},\\
\Delta_{\rm int}&=\ln\frac{3+\eta}{3+\eta_0(\alpha)}.
\end{aligned}
\label{eq:fit_contrasts}
\end{equation}
At fixed $\alpha$, both contrasts measure departures from
the centered exponential profile ($\lambda=0$, $\beta=\alpha$).
By Eq.~\eqref{eq:alphaav_acoustic}, $\Delta_{\rm av}$ compares
the instantaneous linear acoustic response relative to its
weighted time average with that of the centered profile,
evaluating each at its averaged maximum.
The contrast $\Delta_{\rm int}$ measures how $\Cb(\tilde r_m)/\Cc(\tilde r_m)$, the interior mean relative to the compaction peak, differs from that of the centered exponential profile.
Both contrasts vanish for the centered exponential family.
To respect the Type-I bound, we use
\begin{equation}
\Lambda_c=\ln\frac{\delta_c}{2/3-\delta_c},\qquad
\Lambda_{c,0}=\ln\frac{\delta_{c,0}}{2/3-\delta_{c,0}},
\label{eq:fit_logit}
\end{equation}
which in the initial geometry is $\ln[(1-J_m^2)/J_m^2]$.
For the profile families and range $0.15\le\alpha\le30$ sampled
here, our reduced calibration is
\begin{align}
\Lambda_{c,\mathrm{pred}}&=\Lambda_{c,0}
+b_{\rm av}\Delta_{\rm av}
+b_{\rm int}\Delta_{\rm int}\ln\alpha,
\nonumber\\
\delta_{c,\mathrm{pred}}&=
\frac{2/3}{1+e^{-\Lambda_{c,\mathrm{pred}}}},
\label{eq:predicted_threshold}
\end{align}
with $b_{\rm av}=-0.2211$ and $b_{\rm int}=0.7515$ when calibrated
on all the non-reference $\Kr$ cases above: three profile
parameters and two fitted correction coefficients.
The factor $\ln\alpha$ modulates the interior correction
with peak sharpness. For a non-degenerate peak define
\begin{equation}
d_\kappa=\sqrt{-\frac{\Cc(\tilde r_m)}
{\partial_{\tilde r}^2\Cc(\tilde r_m)}}
=\frac{\tilde r_m}{2\sqrt\alpha},
\label{eq:curvature_scale_fit}
\end{equation}
so that $\ln\alpha=-2\ln(2d_\kappa/\tilde r_m)$.
In the weak-amplitude reference, $d_\kappa/c_s$ is the associated
sound-crossing time, to be compared with $\tau_m=\tilde r_m/c_s$.
The acoustic interpretation therefore gives a physical basis
for combining the interior contrast with the relative timescale
associated with peak curvature. The improved description
of the numerical thresholds supports the relevance of this
complementary acoustic information, even though the specific
combination and its coefficients are determined empirically.

We tested candidate terms built from the two contrasts and their
products with $\ln\alpha$, selecting at most two terms.
We select the terms and penalty strength using only the
families included in each fit, obtaining the same form
of Eq.~\eqref{eq:predicted_threshold} in every excluded-family
test. For the reported calibration, each fitted term is first
normalized to unit weighted root mean square (RMS).
We then apply a small quadratic penalty of strength $10^{-3}$
to limit the size of the fitted coefficients.
Their signs remain unchanged across the tests, and removing
the penalty or changing the weights leaves the improvement
essentially unchanged.

Table~\ref{tab:calibration_validation} and
Fig.~\ref{fig:calibration_residuals} show that the two-coefficient
form reduces the RMS on excluded $\Kr$ families by a factor
of almost four, with maximum errors below $1\%$. The quoted coefficients are fitted to the full $\Kr$ sample
and define the final calibration. The excluded-family results
in Table~\ref{tab:calibration_validation} use coefficients
refitted separately for each test.

The $\zeta$ sequence provides an independent test.
For a fixed shape of $\zeta_p(r)$, the parameters
$\alpha$, $\eta$ and $\aav$ generally vary with its
amplitude because the relation between $\zeta_p(r)$
and the compaction function is non-linear.
The descriptive comparison in Fig.~\ref{fig:threshold_work}
evaluates the reference at the measured critical geometry.
For a prediction, we instead recompute the geometry at each
trial amplitude and solve
$\delta=\delta_{c,\mathrm{pred}}
[\alpha(\delta),\eta(\delta),\aav(\delta)]$
with coefficients calibrated on $\Kr$ profiles only, where
$\delta$ denotes the trial peak compaction.
The amplitude and geometry are thus determined self-consistently.
A unique solution is found for all 33 profiles.
The lower block of Table~\ref{tab:calibration_validation} shows
that the correction also improves the predictions for this
sequence, although less strongly than for the $\Kr$ profile families,
reproducing the thresholds to within about one per cent.

In conclusion, the calibration links residual threshold differences
to the complementary information carried by $\eta$ and $\aav$
about the interior and the region beyond the compaction peak,
while the one-parameter fit~\eqref{eq:smooth_alpha_fit}
remains sufficient for many practical applications.

\par\noindent
\begin{minipage}[t]{\columnwidth}
\vspace{0pt}
\setlength{\abovecaptionskip}{0pt}
\makeatletter\def\@captype{table}\makeatother
\caption{Relative threshold errors (per cent),
defined as $100(\delta_{c,\mathrm{est}}/\delta_c-1)$,
where $\delta_{c,\mathrm{est}}$ is the estimated threshold and
$\delta_c$ is the numerical value.
The upper block compares one-parameter prescriptions on the
51 centered reference profiles used for the compact fit.
The middle block gives predictions for $\Kr$ families excluded
from calibration, refitting only the two correction
coefficients to the remaining families; its combined RMS
gives equal weight to the four groups.
The lower block gives the independent $\zeta$ test,
using the calibration obtained from $\Kr$ profiles without
refitting, including the two cases requiring extrapolation.
RMS is the root-mean-square error; Maximum is the largest
absolute error.}
\label{tab:calibration_validation}
\begin{ruledtabular}
\small
\renewcommand{\arraystretch}{1.08}
\begin{tabular}{lrrr}
\multicolumn{4}{l}{\textit{Centered reference: 51 profiles}}\\
Prescription & RMS & \multicolumn{2}{r}{Maximum}\\
\hline
2021 fit & 1.20 & \multicolumn{2}{r}{3.52}\\
Gamma-function estimate & 1.67 & \multicolumn{2}{r}{2.28}\\
Compact fit & 0.11 & \multicolumn{2}{r}{$<0.27$}\\
\hline
\multicolumn{4}{l}
{\textit{Predictions for excluded $\Kr$ families}}\\
Withheld group & \shortstack[r]{1-par.\\RMS}
& \shortstack[r]{3-par.\\RMS}
& \shortstack[r]{3-par.\\max}\\
\hline
Core--tail & 0.233 & 0.108 & 0.354\\
Decentered & 1.26 & 0.348 & 0.693\\
Polynomial & 1.12 & 0.284 & 0.781\\
Compensation scale & 0.473 & 0.0742 & 0.175\\
Combined tests & 0.882 & 0.234 & 0.781\\
\hline
\multicolumn{4}{l}
{\textit{Independent $\zeta$ sequence: 33 profiles}}\\
Prescription & RMS & \multicolumn{2}{r}{Maximum}\\
\hline
One parameter & 1.35 & \multicolumn{2}{r}{2.32}\\
Three parameters & 0.909 & \multicolumn{2}{r}{1.13}\\
\end{tabular}
\end{ruledtabular}
\end{minipage}
\par

\par\medskip
\begingroup
\setlength{\fboxsep}{3pt}
\noindent\colorbox{black!5}{%
\parbox{\dimexpr\columnwidth-2\fboxsep\relax}{%
{\centering\textbf{Acoustic interpretation of the threshold\\for primordial black holes}\par}
\smallskip
\noindent
At the ordinary compaction maximum, $\alpha$ fixes the normalized density gradient of the initial growing mode and the local rate of change of the central linear acoustic response, Eqs.~\eqref{eq:growing_gradients} and~\eqref{eq:acoustic_eta_work}. When the sound horizon reaches this initial radius, the normalized response itself is common to all profiles: $\alpha$ distinguishes how rapidly it varies around that time. The increase of the threshold with $\alpha$ is consistent with the stronger initial pressure gradients associated with sharper peaks.

The other two parameters describe complementary aspects of the same response. The parameter $\eta$ fixes its weighted accumulation up to the ordinary compaction peak, whereas $\aav$ compares the instantaneous response with its weighted time average when the sound horizon reaches the averaged maximum, Eqs.~\eqref{eq:acoustic_eta_work} and~\eqref{eq:alphaav_acoustic}. They therefore carry information about the interior distribution and the region beyond the ordinary peak that $\alpha$ alone does not determine. Their contribution to the calibration links this additional information with the residual threshold differences between these families.

This interpretation assumes that the initial acoustic
properties remain dynamically relevant near the primordial black hole
threshold. Testing this assumption requires following both the evolving
profile geometry and the fluid response as criticality is approached. Comparable peak thresholds can coexist with
different interior means because $\alpha$ constrains
the response locally, without fixing its accumulated
interior contribution or its behaviour beyond the peak.
A nearly common $\delta_c(\alpha)$ thus does not
imply a universal critical interior mean.
}%
}
\par
\endgroup
\smallskip

\section{Representative profiles from the power spectrum}\label{sec:spectra}
\noindent
The prescription of~\cite{Musco:2020jjb} constructs
a representative primordial curvature profile from the
two-point correlation function of a Gaussian curvature field,
specified by the dimensionless cosmological power spectrum
$\mathcal P_\zeta(k)$. For a Gaussian field, this
correlation-shaped profile is the conditional mean at a fixed
central value of $\zeta_p$. The spectrum determines its radial
shape, while the threshold calibration assigns its critical
amplitude. 
We keep this profile construction, replacing the gamma-function
threshold estimate with Eq.~\eqref{eq:smooth_alpha_fit}.
The first four steps give the updated one-parameter prescription;
the fifth computes the remaining shape parameters and uses
them to refine the assigned value of the threshold.

\par\medskip
\noindent\textbf{1. Construct the spectral profile.} In the super-horizon limit, where the initial transfer function tends to unity,
\begin{align}
\zeta_p(r)&=B\int\dd\ln k\,\mathcal P_\zeta(k)j_0(kr),
\label{eq:spectral_zeta_profile} \\
\Phi(r)&=B\int\dd\ln k\,\mathcal P_\zeta(k)[j_0(kr)-\cos(kr)],
\label{eq:spectral_phi_profile}
\end{align}
where $\Phi=-r\partial_r\zeta_p$ is proportional to the linear component of the compaction, $j_0(x)=\sin x/x$ and
$B$ sets the profile amplitude, absorbing the overall
spectrum normalization.

\par\smallskip
\noindent\textbf{2. Locate the peak and compute $\alpha_{\rm lin}$.} For the given power spectrum, select the first positive maximum of $\Phi$ from $\partial_r\Phi(r_m)=0$. Its location is independent of $B$, since the normalization in Eq.~\eqref{eq:spectral_phi_profile} factors out of the extremum condition. This condition fixes $k_*r_m$, with $k_*$ the characteristic spectral wavenumber. Differentiating the compaction in Eq.~\eqref{eq:initialC_work}, expressed through Eq.~\eqref{eq:initialmap_work}, gives
\begin{equation*}
\partial_r\Cc=\frac{6(1+w)}{5+3w}(1-\Phi)\partial_r\Phi.
\end{equation*}
On the Type-I branch, $1-\Phi>0$, so this is also the compaction maximum, at which we define the amplitude-independent quantity 
\begin{equation}
\alpha_{\rm lin}=-\frac{r_m^2\partial_r^2\Phi(r_m)}{4\Phi_m},\qquad \Phi_m=\Phi(r_m),
\label{eq:alphalin_spectral}
\end{equation}
the shape parameter of the compaction component linear in $\zeta_p$, denoted $\alpha_G$ in~\cite{Musco:2020jjb}.

\par\smallskip
\noindent\textbf{3. Determine the finite-amplitude shape.} Applying the definition~\eqref{eq:alpha_work} through the coordinate transformation~\eqref{eq:initialmap_work}, the finite-amplitude shape satisfies
\begin{equation}
\alpha=\frac{\alpha_{\rm lin}}{(1-\Phi_m/2)(1-\Phi_m)}.
\label{eq:spectral_shape_conversion}
\end{equation}
We now specialize to radiation, $w=1/3$, evaluating
the threshold fit~\eqref{eq:smooth_alpha_fit} at $\alpha$
rather than $\alpha_{\rm lin}$.
\begin{equation*}
\Cc(\tilde r_m)=\frac23(1-J_m^2),
\qquad J_m=1-\Phi_m.
\end{equation*}
Equating the first relation to the one-parameter estimate
gives a single scalar equation for $\alpha$:
\begin{equation}
\begin{aligned}
J_m(\alpha)&=\sqrt{1-\tfrac32\delta_{c,\mathrm{fit}}(\alpha)},\\
\alpha_{\rm lin}&=\frac\alpha2 J_m(\alpha)[1+J_m(\alpha)].
\end{aligned}
\label{eq:spectral_amplitude}
\end{equation}
Solve the second relation with Eq.~\eqref{eq:smooth_alpha_fit}. Its right-hand side increases monotonically from zero to infinity, giving a unique $\alpha>0$ for every $\alpha_{\rm lin}>0$. 

\par\smallskip
\noindent\textbf{4. Set the one-parameter amplitude.} The estimate $\delta_c=\delta_{c,\mathrm{fit}}(\alpha)$ already provides a good approximation for the profile families tested in Sec.~\ref{sec:calibration}. The normalization
\begin{equation}
B=\frac{1-J_m(\alpha)}{\displaystyle\int\dd\ln k\,\mathcal P_\zeta(k)
[j_0(kr_m)-\cos(kr_m)]}
\label{eq:spectral_normalization}
\end{equation}
fixes the full representative profile at the estimated critical amplitude, using the updated fit~\eqref{eq:smooth_alpha_fit}, which can be
rewritten more compactly as
\begin{equation}
\delta_c=\frac23-\frac4{15}
\left[1+(\alpha/2)^{0.791}\right]^{-1}.
\label{eq:spectral_threshold_fit}
\end{equation}

\par\smallskip
\noindent\textbf{5. Compute $(\eta,\aav)$ and refine the threshold $\delta_c$.} Using the coordinate transformation~\eqref{eq:initialmap_work}, the average in Eq.~\eqref{eq:initialmean_work} becomes
\begin{equation*}
\Cb(\tilde r_m)=\frac3{\tilde r_m^3}\int_0^{r_m}
\Cc\,r^2e^{3\zeta_p}(1-\Phi)\dd r,
\end{equation*}
where $\tilde r_m=r_me^{\zeta_p(r_m)}$. The compaction from Eqs.~\eqref{eq:initialC_work} and~\eqref{eq:initialmap_work} and the interior contrast~\eqref{eq:eta_work} are
\begin{equation*}
\Cc=\frac43\Phi(1-\Phi/2),\qquad
\eta=3\left[\frac{\Cc(\tilde r_m)}{\Cb(\tilde r_m)}-1\right],
\end{equation*}
with the compaction evaluated on the sphere corresponding to $r$. At the same $B$, Eqs.~\eqref{eq:spectral_phi_profile} and~\eqref{eq:alphaav_Phi} give
\begin{equation}
\begin{aligned}
\aav&=\frac{3B}{4\Phi_{\rm av}(1-\Phi_{\rm av}/2)}
\int\dd\ln k\,\mathcal P_\zeta(k)\\
&\quad\times\Big[j_0(kr_{\rm av})-\cos(kr_{\rm av})
-kr_{\rm av}\sin(kr_{\rm av})\Big],
\end{aligned}
\label{eq:spectral_alphaav}
\end{equation}
where $\Phi_{\rm av}=\Phi(r_{\rm av})$ and $r_{\rm av}$ locates the outer maximum of the averaged compaction. It is found by evaluating the transformed average above at that radius and imposing the maximum condition~\eqref{eq:alphaav_slope}, $\Cb(\tilde r_{\rm av})=\Cc(\tilde r_{\rm av})$, with \mbox{$\tilde r_{\rm av}=r_{\rm av}e^{\zeta_p(r_{\rm av})}$}. 

These expressions give $\eta$ and $\aav$ at the amplitude from step 4. To refine the threshold, keep the spectral shape, $r_m$ and $\alpha_{\rm lin}$ fixed, varying $B$ and recomputing all three parameters until $\Cc(\tilde r_m;B)=\delta_{c,\mathrm{pred}}[\alpha(B),\eta(B),\aav(B)]$ from Eq.~\eqref{eq:predicted_threshold}. At each trial, $J_m=1-\Phi_m(B)$ and $\alpha(B)=2\alpha_{\rm lin}/[J_m(1+J_m)]$. This is an amplitude refinement, solved numerically, for example by bisection; for the examples below we find a unique Type-I root within the calibration domain.

\begin{table}[b!]
\caption{Parameters of representative profiles at the amplitudes assigned by the gamma-function prescription of~\cite{Musco:2020jjb} (upper block), by step 4 with the compact fit (middle block), and refined self-consistently by step 5 (lower block). The threshold column gives $\delta_{c,\gamma}$, $\delta_{c,\mathrm{fit}}$ and $\delta_{c,\mathrm{pred}}$, respectively; all parameters and averages are evaluated at the corresponding amplitude. These are calibrated predictions, not measurements from new simulations.}\label{tab:spectral_eta}
\begin{ruledtabular}
\small\setlength{\tabcolsep}{3pt}
\begin{tabular}{lrrrrr}
Spectrum & $\alpha$ & $\eta$ & $\aav$ & $\delta_c$ & $\Cb_c(\tilde r_m)$\\
\hline
\multicolumn{6}{c}{Gamma-function prescription (2021)}\\
\hline
Monochromatic & 6.33 & 1.43 & 3.95 & 0.595 & 0.403\\
Lognormal, $\Delta=0.3$ & 4.12 & 1.26 & 2.54 & 0.572 & 0.402\\
Lognormal, $\Delta=0.6$ & 1.45 & 0.827 & 1.01 & 0.510 & 0.400\\
Lognormal, $\Delta=1$ & 0.509 & 0.440 & 0.413 & 0.458 & 0.399\\
\hline
\multicolumn{6}{c}{Step 4: one-parameter assignment}\\
\hline
Monochromatic & 5.97 & 1.40 & 3.83 & 0.588 & 0.400\\
Lognormal, $\Delta=0.3$ & 4.07 & 1.26 & 2.52 & 0.570 & 0.402\\
Lognormal, $\Delta=0.6$ & 1.51 & 0.842 & 1.03 & 0.518 & 0.405\\
Lognormal, $\Delta=1$ & 0.529 & 0.450 & 0.425 & 0.469 & 0.408\\
\hline
\multicolumn{6}{c}{Step 5: three-parameter refinement}\\
\hline
Monochromatic & 5.74 & 1.39 & 3.74 & 0.583 & 0.398\\
Lognormal, $\Delta=0.3$ & 3.92 & 1.24 & 2.47 & 0.564 & 0.399\\
Lognormal, $\Delta=0.6$ & 1.48 & 0.835 & 1.02 & 0.514 & 0.402\\
Lognormal, $\Delta=1$ & 0.526 & 0.449 & 0.424 & 0.467 & 0.407\\
\end{tabular}\end{ruledtabular}
\end{table}

\par\medskip
\noindent\textbf{Spectral examples and interpretation.} The subpercent accuracy quoted for the fit applies to the centered exponential reference sequence within its calibration interval; predictions for different spectral profiles retain the residual family dependence examined in Sec.~\ref{sec:calibration}. Table~\ref{tab:spectral_eta} considers a monochromatic spectrum   
\begin{equation}
\mathcal P_\zeta(k) \propto \delta_D(\ln(k/k_*))
\end{equation}
and lognormal spectra
\begin{equation}
\mathcal P_\zeta(k) \propto \exp\!\left[-\frac{\ln^2(k/k_*)}{2\Delta^2}\right],
\end{equation}
 where $k_*$ is the central wavenumber and $\Delta$ is
the logarithmic width of the lognormal spectrum. The lognormal representative density profiles are centrally peaked. The monochromatic profile has a weak off-centre maximum, which becomes less pronounced with the updated prescription and the subsequent refinement (Appendix~\ref{app:monochromatic}).

The critical interior means in Table~\ref{tab:spectral_eta} remain close to $0.4$. Their proximity to this value is a geometrical consistency check, rather than an independent verification of a universal critical mean: the one-parameter fit is calibrated on the centered reference sequence, and the correction on the simulated $\Kr$ profile families.

The opposite shifts relative to the gamma-function
prescription originate in the updated reference, which
is lower at the larger $\alpha$ of the monochromatic
and narrowest lognormal spectra, and higher at the
smaller $\alpha$ of the broader spectra.
The self-consistent three-parameter refinement subsequently lowers all four estimates.

\section{Discussion and conclusions}\label{sec:conclusions}

\noindent In a radiation dominated universe, the linear gravitational potential at a point is the uniform volume average of its primordial value within a sphere whose radius is the sound horizon. As the sphere grows, it samples the initial profile shell by shell. The early response of the fluid therefore depends on how the perturbation is distributed in space, and not only on its height.

We have described this distribution with three shape parameters. The peak-curvature parameter $\alpha$ measures how sharp the compaction peak is; the interior contrast $\eta$ measures how much the peak stands above the average of the region it encloses; the curvature $\aav$ at the maximum of the averaged compaction probes the profile beyond the peak. All three have a direct meaning in the linear acoustic response: $\alpha$ sets how quickly the response changes as the sound horizon crosses the peak, $\eta$ how much the interior has contributed by that time, and $\aav$ compares the instantaneous response with its weighted time average when the sound horizon reaches the averaged maximum. For a single overdense region with one outer edge, $\aav$ also locates the averaged maximum inside, on or outside that edge according as $\aav$ is below, equal to or above $3/4$. The geometrical and normalized growing-mode relations hold for constant $w$, whereas the uniform acoustic average is specific to radiation.

Comparing with collapse simulations, we find that the critical peak compaction depends mainly on $\alpha$, even for profiles with very different interiors. Their initial interior averages  at threshold, however, can vary substantially. The commonly used rule that the critical averaged compaction is close to $0.4$ therefore works approximately for the simple centered families examined, but does not extend unchanged to the decentered ones. For these profiles, $\eta$ still relates the peak threshold to the critical interior mean, without requiring the latter to be universal. 

We also provide a compact one-parameter fit and a self-contained three-parameter calibration. The reduction of residual differences between the families studied supports the complementary geometrical roles of the three parameters. These prescriptions update the construction of representative profiles from the power spectrum, allowing the critical amplitude and the three shape parameters to be determined self-consistently. The resulting critical interior means remain close to the usual reference value for the spectral examples considered, expressing the consistency of the prescription rather than an independent verification of universality.

Future work could test the non-linear acoustic response through horizon entry at second order in perturbation theory~\cite{Bartolo:2005kv,Bartolo:2006fj,DeLuca:2023tun} and with numerical simulations approaching the critical regime of collapse~\cite{Musco:2012au}, and extend the geometrical description to Type-II profiles. A statistical prescription could connect a given power spectrum and primordial curvature statistics to distributions of the shape parameters, computing the primordial black hole thresholds, generalizing the prescription used here.

\begin{acknowledgments}
\noindent
This publication has received funding from the European Union's Horizon Europe research and innovation program under the Marie Sklodowska-Curie COFUND Postdoctoral Programme grant agreement No.~101081355-SMASH. The operation (SMASH project) is co-funded by the Republic of Slovenia and the European Union from the European Regional Development Fund. Co-funded by the European Union. Views and opinions expressed are, however, those of the authors only and do not necessarily reflect those of the European Union or the European Research Executive Agency (REA). Neither the European Union nor the REA can be held responsible for them.
A.R. thanks the NYU Abu Dhabi Physics Department for kind hospitality and acknowledges support from the Swiss National Science Foundation (project number CRSII5\_213497). We acknowledge the use of Claude
(Anthropic) and ChatGPT (OpenAI) as research assistance tools for plotting, data analysis, and text editing. We take full responsibility for the scientific ideas and the content of the manuscript.
\end{acknowledgments}

\section*{Data availability}
\noindent
The numerical threshold data and analysis scripts used in this work,
together with a guide to their use, will be deposited in a public
repository. The link will be provided in the next revision.

\appendix

\section{The acoustic kernel}
\label{app:green}
\setcounter{equation}{0}
\renewcommand{\theequation}{A\arabic{equation}}
\subsection{Construction and generalization}\label{app:kernelconstruction}
\noindent
At first order, for adiabatic perturbations without anisotropic stress, the longitudinal-gauge potential obeys
\begin{equation}
\Psi''+3(1+c_s^2)\mathcal{H}\Psi'
+\left[2\mathcal{H}'+(1+3c_s^2)\mathcal{H}^2-c_s^2\nabla^2\right]\Psi=0 .
\label{eq:A1}
\end{equation}
In radiation, $c_s^2=1/3$ and $\mathcal H=1/\tau$ cancel the mass term. With $\ell=c_s\tau$ and $\partial_\tau=c_s\partial_\ell$, Eq.~\eqref{eq:A1} becomes
\begin{equation}
\left[\partial_\ell ^2+\frac{4}{\ell}\,\partial_\ell -\nabla^2\right]\Psi=0 .
\label{eq:A2}
\end{equation}
{This is an Euler--Poisson--Darboux equation; the operator acting on $\ell$ has the form of a radial Laplacian in five dimensions.}

Since $\nabla_x^2W(\mathbf x-\mathbf y;\ell)=\nabla_y^2W(\mathbf x-\mathbf y;\ell)$, it suffices to check the kernel~\eqref{eq:W}. Set $\rho=|\mathbf y|$. Below, $\delta_D$ denotes the Dirac delta distribution evaluated at $\ell-\rho$, and $\delta_D'$ its derivative with respect to that argument. The radius derivative is
\begin{equation}
\partial_\ell W=-\frac{3W}{\ell}+\frac{3}{4\pi\ell^3}\delta_D.
\end{equation}
{Combining the two $\ell$-derivative terms in Eq.~\eqref{eq:A2} cancels the step-function terms.} Using $\partial_\rho\delta_D=-\delta_D'$ and \mbox{$\rho\delta_D=\ell\delta_D$} gives
\begin{equation}
\left(\partial_\ell^2+\frac4\ell\partial_\ell\right)W
=\frac{3}{4\pi\ell^3}\left(\delta_D'-\frac2\ell\delta_D\right)
=\nabla_y^2 W.
\label{eq:A4}
\end{equation}
Thus Eq.~\eqref{eq:Green} solves Eq.~\eqref{eq:A1} for $\ell>0$. {The normalized kernel tends to a Dirac delta as $\ell\to0$, recovering the primordial potential.}

For a perfect fluid with constant $0<w\le1$, $c_s^2=w$ and $\Hc=2/[(1+3w)\tau]$. The acoustic restriction $w>0$ gives a real sound speed; $w=0$ is the pressureless limit, whereas $w<0$ gives $c_s^2<0$ for this adiabatic barotropic fluid. Substitution into Eq.~\eqref{eq:A1} gives
\begin{equation}
\Psi_k''+\frac{6(1+w)}{1+3w}\frac{\Psi_k'}\tau+wk^2\Psi_k=0.
\label{eq:constantw_potential}
\end{equation}
Here $2\Hc'+(1+3w)\Hc^2=0$, so the zeroth-order potential term cancels for every constant $w$. The special role of radiation appears in the equation for $a\Rc$, derived below.

The regular growing-mode transfer function is~\cite{Domenech:2019wscalar}
\begin{equation}
\begin{aligned}
T_w(x)&=2^\nu\Gamma(\nu+1)\frac{J_\nu(x)}{x^\nu},\\
\nu&=\frac{5+3w}{2(1+3w)},\qquad x=k\ell,\quad\ell=\sqrt w\,\tau,
\end{aligned}
\label{eq:constantw_transfer}
\end{equation}
where $J_\nu$ is the Bessel function of the first kind and $T_w(0)=1$.
In the linear regime, the primordial Bardeen potential is
\begin{equation}
{\Psi_p=-\frac{3(1+w)}{5+3w}\zeta_p.}
\label{eq:constantw_primordial}
\end{equation}
Angular integration and the beta-function integral give its real-space kernel,
\begin{equation}
\begin{aligned}
W_w(\mathbf y;\ell)&=\frac{\Gamma(\nu+1)}{\pi^{3/2}\Gamma(\nu-1/2)\ell^3}\\
&\quad\times\left(1-\frac{|\mathbf y|^2}{\ell^2}\right)^{\nu-3/2}
\Theta(\ell-|\mathbf y|).
\end{aligned}
\label{eq:constantw_kernel}
\end{equation}
It obeys
\begin{equation}
\begin{aligned}
\int\dd^3y\,W_w&=1,\\
\int\dd^3y\,e^{-i\mathbf k\cdot\mathbf y}W_w&=T_w(k\ell),
\end{aligned}
\label{eq:constantw_kernel_properties}
\end{equation}
{so the convolution~\eqref{eq:Green} extends by replacing $W$ with $W_w$.} The exponent of the radial weight is
\begin{equation*}
\nu-\frac32=\frac{1-3w}{1+3w}.
\end{equation*}
The weight is uniform only for $w=1/3$, when Eq.~\eqref{eq:constantw_kernel} reduces to Eq.~\eqref{eq:W}. For $0<w<1/3$ the weight decreases towards the sound front, {while for $w>1/3$ the kernel diverges towards the sound front, $|\mathbf y|=\ell$, but remains integrable.} Thus changing $w$ alters the acoustic weighting as well as the sound speed; the simple uniform-average reconstruction in the main text is the radiation case.

\subsection{Geometrical origin}\label{app:kernelgeometry}
\noindent The geometrical role of the trace can be seen by combining Eqs.~\eqref{eq:R} and~\eqref{eq:constantw_potential}. {For the constant-$w$ fluid considered above, the comoving curvature first satisfies}
\begin{equation}
{\Rc''+2\Hc\Rc'-w\nabla^2\Rc=0.}
\label{eq:comoving_curvature_wave}
\end{equation}
{Rescaling by $a$ gives}
\begin{equation}
\begin{gathered}
(a\Rc)''-w\nabla^2(a\Rc)-\frac{a''}{a}(a\Rc)=0,\\
\frac{a''}{a}=\frac{4\pi}{3}a^2(\rho_b-3p_b).
\end{gathered}
\label{eq:trace_acoustic_wave}
\end{equation}
The second relation follows from the background Einstein equations: the Ricci scalar is $6a''/a^3=8\pi(\rho_b-3p_b)$. A vanishing trace $T^\mu{}_{\mu}=-\rho_b+3p_b=0$ therefore removes the background-curvature term from the wave equation for $a\Rc$. {In radiation, $a\propto\tau$ and the primordial curvature satisfies
\mbox{$\Rc_p=-\zeta_p=3\Psi_p/2$} in the conventions of Sec.~\ref{sec:start}.
For the regular growing mode, $\Rc$ approaches the finite value $\Rc_p$ as $\tau\to0$;
the rescaled field $a\Rc$ therefore vanishes with $a$, while differentiating the product fixes its initial derivative:}
\begin{equation*}
(a\Rc)(\mathbf x,0)=0,\qquad
(a\Rc)'(\mathbf x,0)=a'(0)\Rc_p(\mathbf x).
\end{equation*}
{Kirchhoff's formula for the three-dimensional wave equation then gives}
\begin{equation}
\begin{aligned}
(a\Rc)(\mathbf x,\tau)&=\frac\tau{4\pi}\int\dd\Omega_{\hat n}\,
(a\Rc)'(\mathbf x+\ell\hat n,0),\\
\Rc(\mathbf x,\tau)&=\frac1{4\pi}\int\dd\Omega_{\hat n}\,
\Rc_p(\mathbf x+\ell\hat n),
\end{aligned}
\label{eq:kirchhoff_curvature}
\end{equation}
where $\ell=c_s\tau$ and $\hat n$ is a unit vector. The second line follows because $a=a'\tau$: dividing by $a$ cancels the factor $a'\tau$ from the initial-velocity data. This is the surface mean of the primordial comoving curvature; it also follows from the spherical-mean identity~\eqref{eq:id} with the same regular initial data.

Equation~\eqref{eq:R} can be written as
\begin{equation*}
(\tau^3\Psi)'=2\tau^2\Rc.
\end{equation*} Regularity excludes the homogeneous solution proportional to $\tau^{-3}$. Integrating and changing the radial variable to $s=c_su$ gives
\begin{equation}
\begin{aligned}
\Psi(\mathbf x,\tau)
&=\frac2{\tau^3}\int_0^\tau u^2\Rc(\mathbf x,u)\,\dd u\\
&=\frac2{4\pi\ell^3}\int_0^\ell s^2\dd s\int\dd\Omega_{\hat n}\,
\Rc_p(\mathbf x+s\hat n)\\
&=\frac3{4\pi\ell^3}\int_{|\mathbf y-\mathbf x|\le\ell}
\Psi_p(\mathbf y)\,\dd^3y.
\end{aligned}
\label{eq:trace_surface_to_volume}
\end{equation}
The last line uses $\Rc_p=3\Psi_p/2$ and $\dd^3y=s^2\dd s\,\dd\Omega_{\hat n}$. {The factor $u^2\dd u$ thus supplies the radial volume weight, recovering the uniform average in Eq.~\eqref{eq:Green}.}

\section{Misner--Sharp formulation}\label{app:misnersharp}
\setcounter{equation}{0}
\renewcommand{\theequation}{B\arabic{equation}}
\subsection{Field equations}\label{app:MS}
\noindent
In spherical symmetry the comoving orthogonal metric is
\begin{equation}
\dd s^2=-A^2(t,r)\dd t^2+B^2(t,r)\dd r^2+R^2(t,r)\dd\Omega^2.
\end{equation}
For a perfect fluid, the proper derivatives and kinematic variables are
\begin{equation}
D_t\equiv\frac1A\partial_t,\quad D_r\equiv\frac1B\partial_r,
\quad U\equiv D_tR,\quad\Gamma\equiv D_rR.
\end{equation}
{The Misner--Sharp constraint, radial mass equation and lapse relation are}~\cite{Misner:1964je,Musco:2018rwt}
\begin{align}
\Gamma^2&=1+U^2-\frac{2M}{R},\label{eq:MSconstraint}\\
D_rM&=4\pi\rho R^2\Gamma,\label{eq:MSmass}\\
{D_r\ln A}&{=-\frac{D_rp}{\rho+p},}
\label{eq:MSlapse}
\end{align}
while the evolution equations are
\begin{align}
D_tR&=U,\qquad D_tM=-4\pi pR^2U,\\
D_tU&=-\frac{\Gamma}{\rho+p}D_rp-\frac{M}{R^2}-4\pi pR,
\label{eq:MSaccel}\\
D_t\rho&=-(\rho+p)\Theta,\label{eq:MScontinuity}
\end{align}
and the equation of state $p=p(\rho)$ closes the system.
The fluid expansion is
\begin{equation}
\Theta=\frac{D_tB}{B}+\frac{2U}{R}
=\frac{D_rU}{\Gamma}+\frac{2U}{R}.
\end{equation}
The second expression follows from the radial momentum constraint, $D_tB/B=D_rU/\Gamma$, for $\Gamma\ne0$. At a regular centre $\Theta\to3U/R$. On an outward regular branch the outgoing null expansion is $2(U+\Gamma)/R$.

\subsection{Mass and compaction averages}\label{app:volumemeasures}
\noindent
On a fixed comoving slice, the proper-volume element on an outward branch with $\Gamma>0$ is
\begin{equation}
\dd V_{\rm proper}=4\pi R^2B\,\dd r
=\frac{4\pi R^2}{\Gamma}\,\dd R.
\label{eq:propervolume_work}
\end{equation}
The radial mass equation~\eqref{eq:MSmass}, with $\Gamma=B^{-1}\partial_rR$, gives
\begin{equation}
\partial_rM=4\pi\rho R^2\partial_rR,
\qquad \dd M=\rho\Gamma\,\dd V_{\rm proper}.
\label{eq:massmeasure_work}
\end{equation}
The factor $\Gamma$ cancels the $1/\Gamma$ of the proper-volume measure, and integrating from a regular centre yields
\begin{equation}
{M(R)=4\pi\int_0^R\rho(s)s^2\dd s.}
\label{eq:MSintegratedmass}
\end{equation} Subtracting the background mass within the same areal radius, $M_b(R)=4\pi\rho_b R^3/3$, gives the compaction
\begin{equation}
\Cc(R)=\frac{2[M(R)-M_b(R)]}{R}
=\frac{8\pi}{R}\int_0^R[\rho(s)-\rho_b]s^2\dd s.
\label{eq:compactionmass_work}
\end{equation}
The interior compaction average adopted in the main text uses this areal-radius measure:
\begin{equation}
\Cb(R)=\frac3{R^3}\int_0^R\Cc(s)s^2\dd s,
\quad R\partial_R\Cb=3(\Cc-\Cb).
\label{eq:compactionaverageMS_work}
\end{equation}
{A proper-volume average includes $1/\Gamma$ in both its integral and its normalization.}

{At leading gradient order on the initial slice, the geometrical variables satisfy}
\begin{equation*}
{R=a\tilde r,\qquad \Gamma=J=\sqrt{1-\Kr\tilde r^2}.}
\end{equation*}
{For constant $p=w\rho$, the growing-mode density contrast is}~\cite{Musco:2018rwt,Harada:2015yda}
\begin{equation}
\frac{\rho-\rho_b}{\rho_b}
=\frac{1+w}{(5+3w)(aH)^2}\left(3K+\tilde{r}\partial_{\tilde{r}}K\right).
\label{eq:initialdensityMS_work}
\end{equation}
Using $H^2=8\pi\rho_b/3$ in Eq.~\eqref{eq:compactionmass_work}, the integral of $\partial_{\tilde{r}}(\tilde{r}^3K)$ recovers the general normalization in Eq.~\eqref{eq:initialC_work}, reducing to $\Cc=2K\tilde r^2/3$ for radiation. Equation~\eqref{eq:compactionaverageMS_work} then reduces to Eq.~\eqref{eq:initialmean_work}, whereas the proper-volume weight {is} $\tilde{r}^2\dd\tilde{r}/J$.

\section{Perturbative fluid motion}
\label{app:longitudinal}
\setcounter{equation}{0}
\renewcommand{\theequation}{C\arabic{equation}}

\subsection{Fluid expansion and central limit}
\label{app:expansionscalar}
\noindent
{In radiation domination, we rederive the central rate~\eqref{eq:centralrate} from the longitudinal-gauge fluid expansion at first order in amplitude.} With the metric~\eqref{eq:longitudinalmetric}, normalization gives
\begin{equation}
u_L^0=a^{-1}(1-\Psi),\qquad
u_L^i=a^{-1}\partial^iv_L.
\end{equation}
The determinant is $\sqrt{-g}=a^4(1-2\Psi)$, so the fluid expansion $\Theta=\nabla_\mu u^\mu$, {including its background value $3H$}, is
\begin{equation}
\Theta_L=\frac1a\left(3\Hc-3\Hc\Psi-3\Psi'
+\nabla^2v_L\right).
\label{eq:thetaL}
\end{equation}
The longitudinal momentum constraint is~\cite{Malik:2008im}
\begin{equation}
v_L=-\frac{\Psi'+\Hc\Psi}{2\Hc^2}.
\label{eq:vLconstraint}
\end{equation}
{To obtain the expansion on comoving orthogonal slices, we transform its perturbation about the homogeneous background $\bar\Theta=3H$, using the temporal shift $T=v_L$ and the convention
\mbox{$\widetilde{\delta\Theta}=\delta\Theta+\bar\Theta'T$}.
The accompanying spatial shift makes the shell labels comoving, leaving this scalar perturbation unchanged at first order because its background is homogeneous.
Since $\bar\Theta'/\bar\Theta=-2\Hc$, the full comoving expansion is}
\begin{align}
\frac{\Theta_{\rm com}}{3H}
&=1-\Psi-\frac{\Psi'}{\Hc}
+\frac{\nabla^2v_L}{3\Hc}-2\Hc v_L
\nonumber\\
&=1+\frac{\nabla^2v_L}{3\Hc},
\label{eq:thetaComCheck}
\end{align}
where Eq.~\eqref{eq:vLconstraint} cancels the potential terms.

{Using the longitudinal-gauge density contrast
\mbox{$\delta_L\equiv\delta\rho_L/\rho_b$}, we combine the definition of the uniform-density curvature with energy conservation to obtain}
\begin{equation}
\zeta=-\Psi+\frac{\delta_L}{4},\quad
\delta_L'=4\Psi'-\frac43\nabla^2v_L,\quad
\zeta'=-\frac13\nabla^2v_L.
\end{equation}
At a regular spherical centre the Misner--Sharp expansion obeys $\Theta\to3U/R$, hence
\begin{equation}
\lim_{r\to0}\frac{U}{HR}
=\frac{\Theta_{\rm com}(0,\tau)}{3H}
=1-\frac{\zeta'(0,\tau)}{\Hc},
\end{equation}
in agreement with Eq.~\eqref{eq:centralrate}.

\subsection{Comoving shell motion}
\label{app:comovingmotion}
\noindent
To make the finite-shell reconstruction explicit, let $L$
denote the scalar spatial shift from longitudinal to
comoving coordinates, defined by
$x_L^i=x^i+\partial^iL$.
At first order the transformed spatial velocity is
$u_{\rm com}^i=a^{-1}\partial^i(v_L-L')$,
so comoving coordinates require $L'=v_L$.
Since the longitudinal gauge has $E_L=0$, the transformed
spatial deformation potential is $E=L$, giving $E'=v_L$.
Using the temporal shift $T=v_L$ introduced above,
with $\tau_L=\tau+T$, the metric transformation gives
\begin{equation}
\begin{gathered}
\Rc=\Psi-\Hc v_L,\qquad E'=v_L,\\
\delta A=\Psi+\Hc v_L+v_L'.
\end{gathered}
\label{eq:comovingtransformation}
\end{equation}
Differentiating the first relation and using
$\Hc'=-\Hc^2$ in radiation domination, the momentum
constraint~\eqref{eq:vLconstraint} gives
\begin{equation}
\Rc'+\Hc\delta A
=\Psi'+\Hc\Psi+2\Hc^2v_L=0,
\label{eq:comovingmomentum}
\end{equation}
hence $\delta A=-\Rc'/\Hc$.

The angular component of Eq.~\eqref{eq:spatialE}
{determines the relative areal-radius perturbation of Eq.~\eqref{eq:linearMS}, together with its derivative at fixed comoving radius:}
\begin{equation}
\begin{aligned}
\delta R&=-\Rc+\frac{E_{,r}}r,\\
\delta R'&=-\Rc'+\frac{\partial_rv_L}r.
\end{aligned}
\label{eq:areal_radius_perturbations}
\end{equation}
Equation~\eqref{eq:Ulinear} therefore becomes
\begin{align}
\frac{U}{HR}
&=1+\frac{\Rc'}{\Hc}
+\frac1{\Hc}\left(-\Rc'+\frac{\partial_rv_L}{r}\right)
\nonumber\\
&=1+\frac{\partial_rv_L}{\Hc r},
\label{eq:arealratecancellation}
\end{align}
recovering Eq.~\eqref{eq:shellrate}.
The lapse correction thus cancels the explicit
time-dependent curvature contribution to the
areal-radius perturbation.

In spherical symmetry the spatial transformation becomes
\begin{equation}
r_L=r+\partial_rL,\qquad
\left.\frac{\partial r_L}{\partial\tau}\right|_r
=\partial_rv_L.
\label{eq:radialdisplacement}
\end{equation}
The shell label $r$ remains fixed along the fluid motion,
while its longitudinal-gauge coordinate $r_L$ evolves.
Let $\varepsilon_A$ count the perturbation amplitude,
so that $L$, $v_L$ and $\Ba$ are first order.
The temporal shift gives
\begin{equation*}
{\ell_L=c_s\tau_L=\ell+c_sv_L.}
\end{equation*}
Expanding the arguments of the first-order average,
\begin{equation}
\begin{aligned}
\Ba(r_L;\ell_L)
&=\Ba(r;\ell)+(\partial_rL)\partial_r\Ba\\
&\quad+c_sv_L\,\partial_\ell\Ba+O(\varepsilon_A^3)\\
&=\Ba(r;\ell)+O(\varepsilon_A^2).
\end{aligned}
\label{eq:averageargumentshift}
\end{equation}
The same order counting applies to the spatial derivatives
and radial factors multiplying first-order fields in
Eq.~\eqref{eq:finiteacousticrate}.
{At first order, the background-space averages can therefore
be evaluated using the fixed comoving shell label.
The lapse and slicing corrections remain included in the
reconstruction above, while the shift in the arguments of
the first-order fields contributes only at second order.}

\section{Curvature profile reconstruction}
\label{app:initialdiagnostics}
\setcounter{equation}{0}\renewcommand{\theequation}{D\arabic{equation}}
\noindent
The Type-I transformation~\eqref{eq:initialmap_work}, with $\zeta_p(\infty)=0$ and a convergent outer tail, reconstructs $\zeta_p$ {from a specified finite-amplitude initial profile $\Kr$},
\begin{align}
\zeta_p(s)&=\int_s^\infty\left[\frac1{\sqrt{1-K(u)u^2}}-1\right]\frac{\dd u}{u},\nonumber\\
r(s)&=s e^{-\zeta_p(s)},\qquad s=\tilde{r}.
\label{eq:Ktozeta_work}
\end{align}
The coordinate transformation also gives
\begin{equation*}
\partial_{\tilde r}=\frac{e^{-\zeta_p}}{J}\,\partial_r.
\end{equation*}
At the Type-I compaction peak, $\partial_r\Cc=0$, so differentiating the coordinate factor contributes no term to $\partial_{\tilde r}^2\Cc$ there:
\begin{equation*}
{\left.\partial_{\tilde r}^2\Cc\right|_m
=\frac{e^{-2\zeta_p(r_m)}}{J_m^2}\left.\partial_r^2\Cc\right|_m.}
\end{equation*}
Using $\alpha_{\rm lin}$ from Eq.~\eqref{eq:alphalin_spectral}
and $J=1-\Phi$ gives
\begin{equation}
\alpha=\frac{2\alpha_{\rm lin}}{J_m(1+J_m)},\qquad J_m=1-\Phi(r_m).
\label{eq:alphalin_work}
\end{equation}
For Eq.~\eqref{eq:zeta_family_work}, $\alpha_{\rm lin}=\beta_\zeta^2$, which yields Eq.~\eqref{eq:zeta_alpha_family_work}.


\par\smallskip
\noindent\textbf{Calibration profiles.}
{In addition to the profiles of Sec.~\ref{sec:profiles},
the calibration in Sec.~\ref{sec:calibration} uses two further
$\Kr$ families:} polynomially modified exponential profiles,
\begin{equation}
K(\tilde r)=K_0(1+b y^{2n})e^{-y^{2n}},\qquad y=\tilde r/d,
\label{eq:calibration_polynomial}
\end{equation}
and profiles with a flat core and a smooth tail,
\begin{equation}
K(\tilde r)=K_0(1+{\tfrac12 y^2})e^{-y^2/2},\;
{y=\max[\tfrac{\tilde r-s_c}{d},0].}
\label{eq:calibration_core}
\end{equation}
Here $K_0$ sets the amplitude and $d>0$ the radial scale. The polynomial sequences use $n=1,\ldots,5$ and both positive and negative $b$. In the flat-core family, $s_c\ge0$ is the core radius: $K=K_0$ for $\tilde r\le s_c$, with the relative core extent set by $s_c/d$. Parameters are evaluated {at the maxima of the full modified compaction and averaged-compaction profiles.} Family grouping and reference calibration are specified in Sec.~\ref{sec:calibration}.

\par\vspace*{6pt}
\section{Monochromatic profile}\label{app:monochromatic}
\setcounter{equation}{0}\renewcommand{\theequation}{E\arabic{equation}}
\noindent
For a monochromatic curvature spectrum, Eq.~\eqref{eq:spectral_zeta_profile} gives
$\zeta_p(r)=A j_0(x)$, with $x=k_*r$ and amplitude $A$. At leading order in the radiation-era gradient expansion~\cite{Harada:2015yda},
\begingroup
\setlength{\belowdisplayskip}{8pt plus 2pt minus 2pt}
\setlength{\belowdisplayshortskip}{8pt plus 2pt minus 2pt}
\begin{equation}
\delta(t,r)=-\frac4{9(aH)^2}e^{-2\zeta_p}
\left[\nabla_r^2\zeta_p+\frac12(\partial_r\zeta_p)^2\right],
\label{eq:mono_density_general}
\end{equation}
\endgroup
\noindent where $\nabla_r^2=\partial_r^2+2\partial_r/r$. Since $\nabla_r^2\zeta_p=-k_*^2\zeta_p$, this becomes
\begin{equation}
\begin{aligned}
\delta(t,r)&=\frac{4A k_*^2}{9(aH)^2}e^{-2Aj_0(x)}\\
&\quad\times\left[j_0(x)-\frac A2(\partial_xj_0(x))^2\right].
\end{aligned}
\end{equation}
Expanding $j_0=1-x^2/6+O(x^4)$ gives
\begin{equation}
\frac{\delta(t,r)}{\delta(t,0)}=1+\frac{5A-3}{18}x^2+O(x^4).
\label{eq:mono_central_expansion}
\end{equation}
The centre is a local maximum for $A<3/5$ and a local minimum for $A>3/5$.
{At $A=3/5$, the next non-vanishing term gives}
\begin{equation*}
{\left.\frac{\delta(t,r)}{\delta(t,0)}\right|_{A=3/5}
=1-\frac3{200}x^4+O(x^6),}
\end{equation*}
{so the centre remains a flat local maximum.}
The linear density follows $j_0$ and is centered, whereas
{the non-linear relation between curvature and density
can displace the density maximum while leaving the
curvature maximum at the centre.}

For the gamma-function prescription in Table~\ref{tab:spectral_eta}, \mbox{$A_c\simeq{0.63151}$}, the density maximum lies at $k_*r\simeq0.529$ and $\delta_{\max}/\delta(t,0)-1\simeq1.23\times10^{-3}$. At the step-4 amplitude, \mbox{$A_c\simeq{0.61688}$}, the density maximum lies at $k_*r\simeq0.391$ and $\delta_{\max}/\delta(t,0)-1\simeq3.59\times10^{-4}$. At step 5, \mbox{$A_c\simeq{0.60642}$} gives $k_*r\simeq0.243$ and an excess of $5.26\times10^{-5}$. All three amplitudes exceed $3/5$: the weak decentering persists, becoming smaller after refinement.

\makeatletter
\let\originalbibdevice\bib@device
\def\bib@device#1#2{\vskip8pt\originalbibdevice{#1}{#2}}
\makeatother
\bibliography{deltaH}

\end{document}